\documentclass[aps,pre,twocolumn,superscriptaddress]{revtex4-2}

\usepackage{graphicx}
\usepackage{dcolumn}
\usepackage[colorlinks=true,linkcolor=blue,citecolor=blue]{hyperref}
\usepackage{amsmath,amssymb,amsthm}

\begin{document}

\title{Thermoelastic Mayer's Relation: \\
Exact Isobaric-to-Isochoric Transformation in Rubber Elasticity}

\author{Mitsuki~Nagaura}
\affiliation{Department of Chemistry and Biotechnology, The University of Tokyo, Hongo, Bunkyo-ku, Tokyo 113-8656, Japan}
\author{Takamasa~Sakai}
\affiliation{Department of Chemistry and Biotechnology, The University of Tokyo, Hongo, Bunkyo-ku, Tokyo 113-8656, Japan}
\author{Naoyuki~Sakumichi}
\email[Corresponding author: ]{sakumichi@gel.t.u-tokyo.ac.jp}
\affiliation{Department of Chemistry and Biotechnology, The University of Tokyo, Hongo, Bunkyo-ku, Tokyo 113-8656, Japan}
\affiliation{Faculty of Social Informatics, ZEN University, Shinjuku, Zushi, Kanagawa 249-0007, Japan}
\date{\today}

\begin{abstract}
Separating the entropic and energetic contributions to rubber elasticity requires the temperature derivative of the force at constant volume, whereas measurements are performed at constant pressure.
We formulate the transformation between these conditions within macroscopic thermodynamics as a thermoelastic counterpart of Mayer's relation.
The required correction obeys an exact closure relation with the differences between the isobaric and isochoric heat capacities and tangent stiffnesses, which fixes its magnitude but not its sign.
Near the undeformed state, the sign is fixed by thermal expansion, making thermoelastic inversion compatible with purely entropic elasticity.
Beyond isobaric data, the correction requires only the volume dependence of the force, expressed by a single exponent, equal to $1/3$ in the classical Gaussian-network correction.
We derive explicit formulas, exact at finite compressibility, for the neo-Hookean, Mooney--Rivlin, Yeoh, and Gent models.
A reanalysis of the classical data of Anthony \textit{et~al.}\ for natural rubber removes the inversion and, for the volume dependence implied by the Yeoh model, yields a larger energetic fraction at large deformations than the conventional corrections.
\end{abstract}

\maketitle

\section{Introduction}

The thermodynamic coupling between thermal and mechanical state variables in continuous media constitutes a fundamental aspect of classical thermodynamics.
A foundational result in this context is Mayer's relation~\cite{Mayer1842,Landau1980,Callen1985}, which connects the heat capacities at constant pressure and constant volume, $C_P$ and $C_V$:
\begin{equation}
C_P - C_V = \frac{TV\beta^2}{\kappa},
\label{Eq:Mayer1}
\end{equation}
where $T$ is the temperature, $V$ is the volume, $\beta$ is the thermal expansion coefficient, and $\kappa$ is the isothermal compressibility.
Equation~(\ref{Eq:Mayer1}) is the prototype of the transformation of response functions between isobaric (fixed pressure $P$) and isochoric (fixed $V$) conditions.
It follows from macroscopic thermodynamics alone and involves only measurable coefficients.
Mayer first estimated the mechanical equivalent of heat from this difference~\cite{Mayer1842}, on the hypothesis that the work spent in compressing a gas reappears entirely as heat; in modern terms, that the elasticity of a gas is purely entropic.

Joule opened his 1859 memoir on the thermodynamic properties of solids~\cite{Joule1859} by recalling that this equivalence could be assumed only as ``a hypothesis to be tested by experiment,'' and then examined the corresponding question for elastic solids: whether the work of deformation is converted into heat or stored as potential energy.
Today, this question is phrased as the decomposition of the elastic force.
Since the Helmholtz free energy is $A=E-TS$, where $E$ is the internal energy and $S$ is the entropy, the restoring force at fixed temperature and volume, $f=f(T,V,L)\equiv \left(\partial A/\partial L\right)_{T,V}$, with $L$ the specimen length along the direction of the applied force, decomposes as $f=f_S+f_E$, where $f_S\equiv -T\left(\partial S/\partial L\right)_{T,V}$ and $f_E\equiv \left(\partial E/\partial L\right)_{T,V}$ are the entropic and energetic contributions, respectively.
The Maxwell relation $\left(\partial S/\partial L\right)_{T,V}=-\left(\partial f/\partial T\right)_{V,L}$ yields
\begin{equation}
f_S = T\left(\frac{\partial f}{\partial T}\right)_{V,L},
\label{Eq:VFix}
\end{equation}
so that $f_S$ can be determined experimentally from the temperature dependence of the force at fixed volume and length, and $f_E=f-f_S$.
In conventional hard solids such as metals and ceramics, elasticity arises mainly from changes in internal energy; in rubberlike solids, such as rubbers and polymer gels, it is predominantly entropic~\cite{Flory1953,Treloar1975}, which makes them the solid counterpart of the gas in Mayer's hypothesis.

Rubber was the most unusual material in Joule's memoir.
Gough had observed that rubber warms when stretched and contracts when heated under load~\cite{Gough1805}, now known as the Gough--Joule effect.
Joule found, in addition, that vulcanized rubber cools slightly at small extensions and warms only beyond a certain extension, and, at Thomson's suggestion, he verified that the temperature coefficient of the length under tension changes sign accordingly, in quantitative agreement with Thomson's thermodynamic formula~\cite{Thomson1857}.
In modern notation, this formula reads $(\partial T/\partial L)_{S,P}=(T/C_{P,L})(\partial f/\partial T)_{P,L}$, where $C_{P,L}$ is the heat capacity at fixed pressure and length, and the sign change is what is now called thermoelastic inversion: at small extensions, the force at fixed length decreases with increasing temperature~\cite{Meyer1935}.
The same memoir also reports the thermal expansion of rubber and its dilation upon stretching, which, together with the isobaric thermoelastic response, are the ingredients of the transformation considered below.
What was not available to him was the transformation itself: the measurements, like Thomson's formula, refer to constant pressure, whereas his question, through Eq.~(\ref{Eq:VFix}), refers to constant volume.

Because direct measurements at constant volume require the application of hydrostatic pressure~\cite{Allen1963}, thermoelastic measurements are typically performed under isobaric conditions.
The isobaric temperature derivative does not coincide with that of Eq.~(\ref{Eq:VFix}) and yields only an apparent energetic contribution, $f-T(\partial f/\partial T)_{P,L}$, which differs from $f_E$.
The central issue is how to evaluate this difference from quantities measured under isobaric conditions.
Anthony \textit{et~al.}~\cite{Anthony1942} removed the inversion by referring the extension to the temperature-dependent natural length, and explicit corrections to isochoric conditions were subsequently derived from statistical-mechanical models of networks composed of Gaussian chains with affine deformation~\cite{Flory-Ciferri-Hoeve1960,Flory1961,Ciferri1961,Mark1976}.
On the thermodynamic side, the exact identity that converts the isobaric coefficient to the isochoric one has long been known~\cite{Flory1961,Allen1963}.
It has also been expressed in terms of the Elliott--Lippmann anisotropy factor~\cite{Elliott1945} and evaluated at small strains and for Gaussian networks~\cite{Flory1961,Shen1968,Shen1970,Shen1975}. 
Within the phenomenological theory, Creasy~\cite{Creasy1980} derived Flory's relations without approximation from a refined form of the model of Chadwick~\cite{Chadwick1974}, and Ogden~\cite{Ogden1987} gave exact finite-deformation relations.
Roe~\cite{Roe1966} derived the exact relations between the isobaric and isochoric coefficients systematically and showed that the corrections are fixed by the isobaric stress--strain relation together with the volume dependence of the force, which he evaluated from the dilation data of Ref.~\cite{Allen1963}.
Gee~\cite{Gee1987} showed that the measured dilation of stretched rubber exceeds the Gaussian prediction and that the energetic fraction of natural rubber obtained with the Gaussian correction must accordingly be revised downward, from $0.18$ to $0.12$, the value measured directly at constant volume~\cite{Allen1971}.
In practice, however, thermoelastic data are still commonly analyzed with the correction derived for Gaussian networks, which fixes the volume dependence of the force \textit{a priori}.

This practice has three limitations.
First, the correction is applied to systems for which Gaussian statistics is not established.
For example, gels containing large amounts of solvent can exhibit substantial negative energy elasticity originating from solvent effects~\cite{Yoshikawa2021,Sakumichi2021,Fujiyabu2021,Tang2023,Aoyama2023,Shirai2023,Hagita2023}.
Second, even chains that are Gaussian in the undeformed state lose this character under large deformations, a regime that has attracted renewed interest owing to strain-induced crystallization in gels~\cite{Liu2021,Fujiyabu2022}, similar to that in dry rubbers~\cite{Mitchell1968,Toki2000,Zhang2009}.
Third, the microscopic network models presuppose elastic isotropy, whereas soft materials with pronounced elastic anisotropy have been developed in recent years~\cite{Sano2018,Hua2021,Wang2023}.
What is needed is therefore a formulation of the isobaric-to-isochoric transformation that (i) does not rely on microscopic network assumptions, (ii) is expressed in experimentally measurable quantities, and (iii) makes explicit where the constitutive model enters.

In this work, we formulate this transformation within macroscopic thermodynamics as a thermoelastic counterpart of Mayer's relation.
Our aim is not to propose another constitutive model, but to identify the structure of the transformation and the information that it requires.
In Sec.~\ref{Sect.2}, we show that the thermoelastic correction, $f_S-T(\partial f/\partial T)_{P,L}$, obeys an exact closure relation with the differences between the isobaric and isochoric heat capacities and tangent stiffnesses, which fixes its magnitude but, unlike that of $C_P-C_V$, not its sign.
In Sec.~\ref{Sect.3}, we recast the exact relations of Roe~\cite{Roe1966} through corrections that remain regular in the undeformed state, and obtain working formulas for the analysis of isobaric data.
Their only constitutive input is the volume dependence of the force, which we express by a single dimensionless function, the volume exponent of the force, equal to $1/3$ in the classical correction for Gaussian networks.
In Sec.~\ref{Sect.4} and Appendix~\ref{App.Z}, we evaluate this exponent, together with explicit corrections exact at finite compressibility, for the neo-Hookean, Mooney--Rivlin~\cite{Mooney1940,Rivlin1948}, Yeoh~\cite{Yeoh1993}, and Gent~\cite{Gent1996} models, and compare it with published data for natural rubber~\cite{Allen1963,Roe1966,Allen1971}.
In Sec.~\ref{Sect.5}, we show that thermoelastic inversion follows from thermal expansion alone and is compatible with purely entropic elasticity.
In Sec.~\ref{Sect.6}, we reanalyze the classical data of Anthony \textit{et~al.}~\cite{Anthony1942} for natural rubber: the transformation removes the inversion and yields an energetic fraction of order $0.1$, comparable to that measured directly at constant volume~\cite{Allen1971}, and, for the volume dependence implied by the Yeoh model, larger than that given by the conventional corrections at large deformations.
We also show that fixed-length data constrain the energetic fraction only weakly at small stretch, where the transformation amplifies the experimental uncertainties.

\section{Thermoelastic counterpart of Mayer's relation}
\label{Sect.2}

\begin{figure}[t]
\begin{center}
\includegraphics[width=0.9\linewidth]{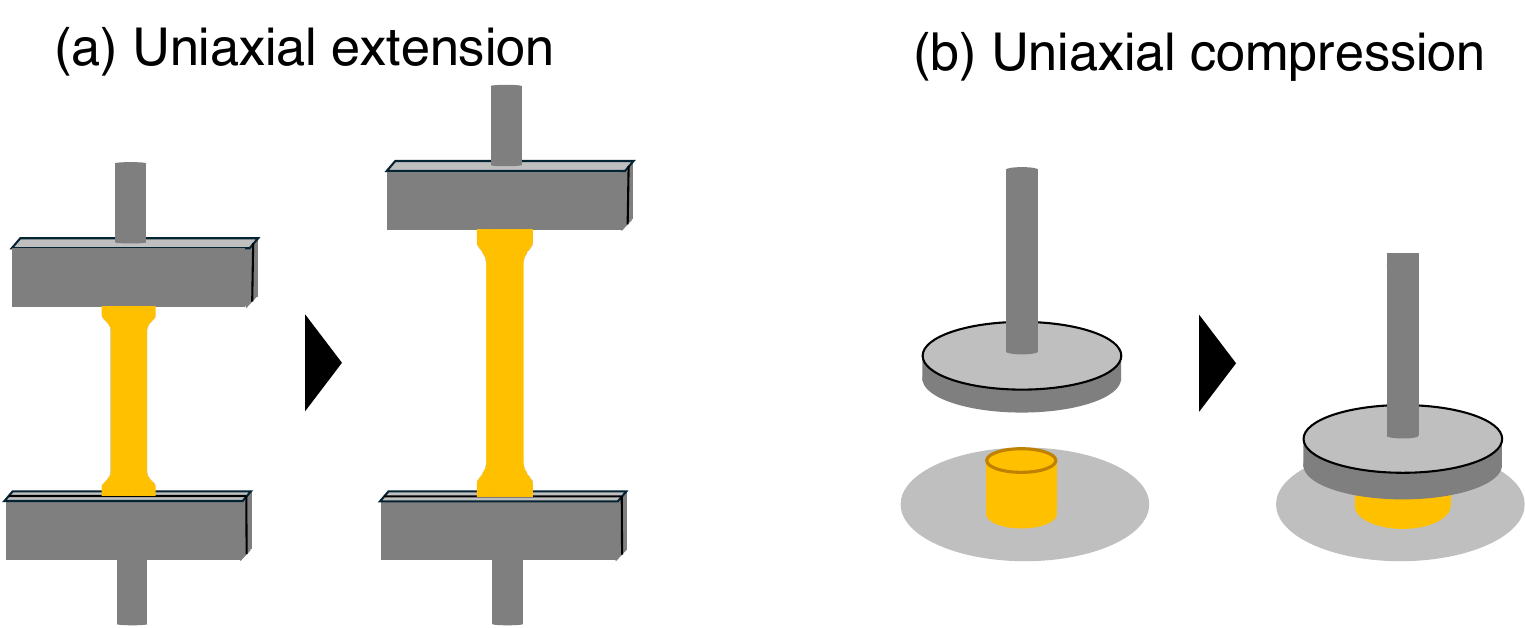}
\caption{
Uniaxial deformations considered in this study: (a) uniaxial extension and (b) uniaxial compression.
In both cases, a force $f$ is applied along a single axis, while the transverse directions are free to deform.
}\label{Fig:1}
\end{center}
\end{figure}

In this section, we develop the isobaric-to-isochoric transformation for thermoelastic systems using the Jacobian technique~\cite{Landau1980}.
After reviewing the technique and the classical Mayer's relation, we define the corrections that convert isobaric temperature derivatives into the intrinsic entropic elasticity, and show that the fixed-length correction obeys an exact closure relation, the thermoelastic counterpart of Mayer's relation.

\subsection{Jacobian technique and the classical Mayer's relation}

The Jacobian determinant for transforming variables $(x,y)$ to $(u,v)$ is defined as
\begin{equation}
\label{Eq:Jacob1}
\frac{\partial(u,v)}{\partial(x,y)}={\begin{vmatrix}\frac{\partial u}{\partial x}&\frac{\partial u}{\partial y}\\
\frac{\partial v}{\partial x}&\frac{\partial v}{\partial y}\end{vmatrix}},
\end{equation}
where the vertical bars denote the determinant.
Jacobians satisfy the identities
\begin{equation}
\label{Eq:Jacob2}
\frac{\partial(u,y)}{\partial(x,y)}={\left(\frac{\partial u}{\partial x}\right)}_y,
\end{equation}
\begin{equation}
\label{Eq:Jacob3}
\frac{\partial(u,v)}{\partial(x,y)}=\frac{\partial(u,v)}{\partial(t,s)}\frac{\partial(t,s)}{\partial(x,y)}.
\end{equation}
These identities extend naturally to higher dimensions.
For example, the Jacobian for transforming $(x,y,z)$ to $(u,v,z)$ takes the same form as Eqs.~(\ref{Eq:Jacob2}) and (\ref{Eq:Jacob3}).

To illustrate the approach, we first rederive the classical Mayer's relation.
The heat capacity at constant volume, $C_V\equiv T\left(\partial S/\partial T\right)_V$, can be rewritten using Eq.~(\ref{Eq:Jacob3}) as
\begin{equation}
C_V=T\frac{\partial(S,V)}{\partial(T,V)}
=T{\left[\frac{\partial(S,V)}{\partial(T,P)}\right]}{\left[\frac{\partial(T,V)}{\partial(T,P)}\right]}^{-1}.
\label{Eq:Cv}
\end{equation}
Expanding the Jacobians with Eqs.~(\ref{Eq:Jacob1}) and (\ref{Eq:Jacob2}), and using the Maxwell relation
$(\partial S/\partial P)_{T}=-(\partial V/\partial T)_{P}$, we obtain
\begin{equation}
\label{Eq:Mayer2}
C_V=C_P+T\frac{{\left(\frac{\partial V}{\partial T}\right)}_{P}^2}{{\left(\frac{\partial V}{\partial P}\right)}_{T}},
\end{equation}
where $C_P\equiv T{\left(\frac{\partial S}{\partial T}\right)}_P$ is the heat capacity at constant pressure.
Introducing the thermal expansion coefficient $\beta=(1/V)(\partial V/\partial T)_{P}$ and the isothermal compressibility $\kappa=-(1/V)(\partial V/\partial P)_{T}$ reduces Eq.~(\ref{Eq:Mayer2}) to Eq.~(\ref{Eq:Mayer1}).
Both $\beta$ and $\kappa$ are experimentally accessible.

\subsection{Uniaxial deformation and stretch ratios}

We now turn to the thermoelasticity of solids under uniaxial deformation (Fig.~\ref{Fig:1}).
Let $L(T,V,f)$ denote the specimen length at temperature $T$, volume $V$, and applied force $f$.
We refer to the zero-force length $L(T,V,0)$ as the natural length.
In thermoelastic experiments, two stretch ratios, $\lambda$ and $\alpha$, are used because the appropriate reference length depends on the experimental protocol.

The stretch ratio $\lambda$ is defined relative to the natural length in a fixed reference state:
\begin{equation}
\lambda = \lambda(T,V,f)\equiv\frac{L(T,V,f)}{L_0},
\label{Eq:def_lambda}
\end{equation}
where $L_0\equiv L(T_0,V_0,0)$, with $V_0$ the equilibrium volume of the undeformed specimen at the reference temperature $T_0$ and pressure $P_0$.
Because $L_0$ is a constant, holding $L$ fixed is equivalent to holding $\lambda$ fixed.
Accordingly, we use $L$ and $\lambda$ interchangeably as the fixed variable in thermodynamic derivatives.
The stretch ratio $\lambda$ is the natural variable in experiments where the specimen length is held fixed and the temperature is varied.

The stretch ratio $\alpha$ is defined relative to the natural length at the same temperature and volume:
\begin{equation}
\alpha = \alpha(T,V,f)\equiv\frac{L(T,V,f)}{L(T,V,0)}.
\label{Eq:def_alpha}
\end{equation}
The stretch ratio $\alpha$ measures the deformation relative to the current natural length, which varies with temperature at constant pressure, and is the natural variable in isothermal stretching experiments.

In what follows, we assume that the specimen at $f=0$ expands and contracts isotropically with $(T,V)$, so that the natural length scales as $V^{1/3}$:
\begin{equation}
L(T,V,0)=\left(\frac{V}{V_0}\right)^{1/3}L_0.
\label{Eq:L0_isotropic}
\end{equation}
Because $V$ is varied not only by temperature but also by pressure, this assumption is stronger than the isotropy of thermal expansion alone: it also requires the zero-force shape to be preserved under hydrostatic compression.
This assumption concerns only the zero-force states, i.e., how the unloaded shape responds to temperature and hydrostatic pressure, and does not require the elastic response to an applied force to be isotropic.
By Eqs.~(\ref{Eq:def_lambda}), (\ref{Eq:def_alpha}), and (\ref{Eq:L0_isotropic}), the two stretch ratios are related by
\begin{equation}
\lambda(T,V,f)=\left(\frac{V}{V_0}\right)^{1/3}\alpha(T,V,f),
\label{eq:alpha_to_lambda}
\end{equation}
so that $\alpha$ measures the change of shape with the volume change removed~\cite{Roe1966} and coincides with $\lambda$ at the reference volume:
$\lambda(T,V_0,f)=\alpha(T,V_0,f)$.
Equation~(\ref{eq:alpha_to_lambda}) gives $L=\alpha L_0(V/V_0)^{1/3}$, which does not involve $T$ explicitly.
Hence, fixing $(V,\alpha)$ is equivalent to fixing $(V,L)$, and Eq.~(\ref{Eq:VFix}) can be rewritten as
\begin{equation}
f_S
=T\left(\frac{\partial f}{\partial T}\right)_{V,L}
=T\left(\frac{\partial f}{\partial T}\right)_{V,\alpha}.
\label{Eq:fS_equiv}
\end{equation}

Strictly, the stretch in isothermal stretching experiments at constant pressure is referred to the natural length at the same temperature and pressure,
\begin{equation}
\bar L(T,P)\equiv L(T,V(T,P,0),0),
\label{Eq:def_Lbar}
\end{equation}
where $V(T,P,f)$ is the volume at temperature $T$, pressure $P$, and applied force $f$.
Since $\alpha=[L/\bar L(T,P)]\,[V(T,P,0)/V]^{1/3}$, this experimental stretch, the variable denoted $\lambda$ in Ref.~\cite{Roe1966}, coincides with $\alpha$ when the load-induced volume change is negligible.

\subsection{Thermoelastic corrections \texorpdfstring{$\Delta_L$ and $\Delta_\alpha$}{Delta\_L and Delta\_alpha}}

To transform thermoelastic derivatives measured under isobaric conditions into the intrinsic entropic elasticity $f_S$ [Eqs.~(\ref{Eq:VFix}) and (\ref{Eq:fS_equiv})], which is common to both choices of stretch variable, we introduce the thermoelastic corrections
\begin{equation}
\Delta_L \equiv f_S - T\left(\frac{\partial f}{\partial T}\right)_{P,L},
\label{Eq:def_DeltaL}
\end{equation}
and
\begin{equation}
\Delta_\alpha \equiv f_S - T\left(\frac{\partial f}{\partial T}\right)_{P,\alpha}.
\label{Eq:def_Deltaalpha}
\end{equation}
Adding $\Delta_L$ (or $\Delta_\alpha$) to the apparent entropic elasticity, $T(\partial f/\partial T)_{P,L}$ [or $T(\partial f/\partial T)_{P,\alpha}$], measured at constant pressure and fixed $L$ (or $\alpha$), recovers $f_S$.
Both corrections remain well defined even in the undeformed state $f=0$.
The corrections $\Delta_L$ and $\Delta_\alpha$ play a role analogous to the term $TV\beta^2/\kappa$ in the classical Mayer's relation [Eq.~(\ref{Eq:Mayer1})]:
they quantify the difference between response functions measured under isobaric and isochoric conditions, and are determined once the equation of state is specified.
In the thermoelastic context, thermodynamic functions are regarded as functions of $(T,V,L)$, with $dA=-S\,dT-P\,dV+f\,dL$, where $P$ is the hydrostatic pressure of the surroundings and $f$ is the axial force applied in addition to it, so that $P=-(\partial A/\partial V)_{T,L}$ and $f=(\partial A/\partial L)_{T,V}$.
Expressions in other variable sets are obtained via the equation of state $P=P(T,V,L)$ and analogous relations.

We derive explicit expressions for $\Delta_L$ and $\Delta_\alpha$ using the Jacobian technique.
Applying Eqs.~(\ref{Eq:Jacob2}) and (\ref{Eq:Jacob3}) to Eq.~(\ref{Eq:VFix}), we obtain
\begin{equation}
f_S=T\frac{\partial(f,V,L)}{\partial(T,V,L)}
=T\frac{\partial(f,V,L)}{\partial(T,P,L)}\frac{\partial(T,P,L)}{\partial(T,V,L)}.
\label{Eq:Jacob_fs}
\end{equation}
Expanding the Jacobians with Eq.~(\ref{Eq:Jacob1}) yields
\begin{equation}
\Delta_L=\beta_L T K \left(\frac{\partial f}{\partial P}\right)_{T,L},
\label{Eq:Shen}
\end{equation}
where $\beta_L =(1/V)(\partial V/\partial T)_{P,L}$ and $K=-V(\partial P/\partial V)_{T,L}$ are the thermal expansion coefficient and the isothermal bulk modulus at fixed specimen length, respectively.

Equation~(\ref{Eq:Shen}) is a classical thermodynamic identity that has been expressed in various equivalent forms~\cite{Flory1961,Allen1963,Roe1966,Shen1968,Shen1975,Creasy1980} and generalized to biaxial stresses by Ogden~\cite{Ogden1987}.
Allen \textit{et~al.}\ used this identity to reconstruct the isochoric stress--temperature coefficient from measured isobaric stress--temperature, stress--pressure, and thermal pressure coefficients, and found agreement with their direct constant-volume measurements~\cite{Allen1963}.
Here, it serves as the starting point of our formulation rather than as a result.

To express $\Delta_L$ in a form convenient for evaluation from the Helmholtz free energy $A(T,V,L)$, we rewrite Eq.~(\ref{Eq:Shen}) using $K=-V(\partial P/\partial V)_{T,L}$ and the chain rule $(\partial P/\partial V)_{T,L}(\partial f/\partial P)_{T,L}=(\partial f/\partial V)_{T,L}$, which gives
\begin{equation}
\Delta_L =-\beta_L T V\left(\frac{\partial f}{\partial V}\right)_{T,L}.
\label{Eq:DeltaLV}
\end{equation}
A similar calculation with $\alpha$ held fixed [Eq.~(\ref{Eq:fS_equiv})] yields
\begin{equation}
\Delta_\alpha=-\beta_\alpha TV\left(\frac{\partial f}{\partial V}\right)_{T,\alpha},
\label{Eq:DeltaalphaV}
\end{equation}
where
\begin{equation}
\beta_\alpha\equiv\frac{1}{V}\left(\frac{\partial V}{\partial T}\right)_{P,\alpha}
\label{Eq:def_beta_alpha}
\end{equation}
is the thermal expansion coefficient at fixed stretch ratio $\alpha$.
[Equations~(\ref{Eq:DeltaLV}) and (\ref{Eq:DeltaalphaV}) correspond to Eqs.~(3.11) and (3.16) of Roe~\cite{Roe1966}, whose corrections are ours divided by $Tf$.]
These expressions involve the force only through its volume derivative, which is the constitutive information required by the corrections.
Section~\ref{Sect.3} casts them into working formulas for isobaric data.

The two corrections obey a simple exact relation.
Because $L=\alpha L_0(V/V_0)^{1/3}$ [Eq.~(\ref{eq:alpha_to_lambda})], the definition of $\beta_\alpha$ gives $(\partial L/\partial T)_{P,\alpha}=\beta_\alpha L/3$, so that subtracting Eq.~(\ref{Eq:def_Deltaalpha}) from Eq.~(\ref{Eq:def_DeltaL}) yields
\begin{equation}
\Delta_L-\Delta_\alpha
=\frac{\beta_\alpha TL}{3}\left(\frac{\partial f}{\partial L}\right)_{T,P}.
\label{Eq:Delta_diff}
\end{equation}
The right-hand side coincides, when the load-induced volume change is negligible, with the correction for the thermal expansion of the natural length introduced by Anthony \textit{et~al.}~\cite{Anthony1942}.
Stability with respect to simultaneous variations of $V$ and $L$ makes the isobaric tangent stiffness $(\partial f/\partial L)_{T,P}$ nonnegative (Sec.~\ref{sec:2D}).
Hence, $\Delta_L\geq\Delta_\alpha$ for $\beta_\alpha>0$ at every deformation.

\subsection{Exact closure relation}
\label{sec:2D}

We now show that $\Delta_L$ obeys an exact closure relation with two other response differences.
We introduce the heat capacities at fixed length,
$C_{V,L}\equiv T(\partial S/\partial T)_{V,L}$ and $C_{P,L}\equiv T(\partial S/\partial T)_{P,L}$,
and the isothermal tangent stiffnesses
$k_V\equiv(\partial f/\partial L)_{T,V}$ and $k_P\equiv(\partial f/\partial L)_{T,P}$.
All of these response functions are evaluated at the same equilibrium state, on a smooth equilibrium branch with finite response coefficients and nonsingular changes of variables.
Their subscripts specify the constraints imposed during the respective infinitesimal variations.
Repeating the derivation of Eq.~(\ref{Eq:Mayer2}) with $L$ held fixed gives
\begin{equation}
C_{P,L}-C_{V,L}=TV\beta_L^{2}K.
\label{Eq:CdiffL}
\end{equation}
For the stiffnesses, the chain rule $k_P=k_V+(\partial f/\partial V)_{T,L}(\partial V/\partial L)_{T,P}$, together with $(\partial V/\partial L)_{T,P}=-(V/K)(\partial f/\partial V)_{T,L}$, which follows from the Maxwell relation $(\partial f/\partial V)_{T,L}=-(\partial P/\partial L)_{T,V}$, gives
\begin{equation}
k_V-k_P=\frac{V}{K}\left(\frac{\partial f}{\partial V}\right)_{T,L}^{2}.
\label{Eq:kdiff}
\end{equation}
An equivalent relation was given in the footnote to Eq.~(33) of Ref.~\cite{Flory1961}.
Equation~(\ref{Eq:kdiff}) identifies $k_P$ as the Schur complement of $K/V$ in the Hessian of $A(T,V,L)$ with respect to $(V,L)$.
Stability against simultaneous variations of $V$ and $L$ at fixed $T$ therefore requires $K>0$ and $k_P>0$, whereas $K>0$ alone suffices for the nonnegativity of both response differences, $C_{P,L}\geq C_{V,L}$ and $k_V\geq k_P$.
Combining Eqs.~(\ref{Eq:DeltaLV}), (\ref{Eq:CdiffL}), and (\ref{Eq:kdiff}) yields the exact closure relation
\begin{equation}
\Delta_L^{2}=T\left(C_{P,L}-C_{V,L}\right)\left(k_V-k_P\right).
\label{Eq:closure}
\end{equation}
Equation~(\ref{Eq:closure}) is the thermoelastic counterpart of Mayer's relation announced at the beginning of this section.
To our knowledge, although each ingredient of Eq.~(\ref{Eq:closure}) is classical, the closure relation itself has not been stated in the context of rubber thermoelasticity.

The three response differences have a common origin: each is the change in a second derivative of the free energy when the constraint of fixed volume is replaced by that of fixed pressure.
Let $V_*(T,P,L)$ be the equilibrium volume, defined locally by $(\partial A/\partial V)_{T,L}=-P$, and let $\mathcal{G}(T,P,L)\equiv A(T,V_*,L)+PV_*$.
Subscripts on $A$ and $\mathcal{G}$ denote partial derivatives.
For $x_i,x_j\in\{T,L\}$, stationarity with respect to $V$ gives $\mathcal{G}_i=A_i$ and $(\partial V_*/\partial x_j)_P=-A_{jV}/A_{VV}$, so that $\mathcal{G}_{ij}=A_{ij}-A_{iV}A_{jV}/A_{VV}$, with $A_{TV}=-\beta_LK$, $A_{VL}=(\partial f/\partial V)_{T,L}$, and $A_{VV}=K/V$, that is,
\begin{equation}
\begin{split}
&\begin{pmatrix}
(C_{P,L}-C_{V,L})/T & \Delta_L/T\\
\Delta_L/T & k_V-k_P
\end{pmatrix}\\
&\qquad=\frac{1}{A_{VV}}
\begin{pmatrix}A_{TV}\\ A_{VL}\end{pmatrix}
\begin{pmatrix}A_{TV}& A_{VL}\end{pmatrix},
\end{split}
\label{Eq:rank_one}
\end{equation}
whose entries are Eqs.~(\ref{Eq:CdiffL}), (\ref{Eq:DeltaLV}), and (\ref{Eq:kdiff}).
The matrix has rank at most one, and Eq.~(\ref{Eq:closure}) is the vanishing of its determinant: the difference in the cross response equals in magnitude the geometric mean of the differences in the two direct responses, as an equality because a single degree of freedom, the volume, is relaxed.
Equation~(\ref{Eq:closure}) thus has the structure of a Prigogine--Defay ratio~\cite{Prigogine1954} equal to unity, which holds for systems with a single internal variable~\cite{Davies1953}.
For $\beta_L\neq0$, the three differences form a geometric progression, $(C_{P,L}-C_{V,L})/T:\Delta_L/T:(k_V-k_P)=1:s:s^{2}$, with common ratio $s\equiv A_{VL}/A_{TV}=(\partial V/\partial L)_{T,P}/(V\beta_L)$.

Two consequences follow.
First, the magnitude of the thermoelastic correction is fixed by a calorimetric and a mechanical response difference: in principle, $|\Delta_L|$ can be obtained from heat-capacity and stiffness measurements alone, providing an independent consistency check on thermoelastic data.
For a nearly incompressible material, with finite $\beta_L$ and $(\partial f/\partial V)_{T,L}$, $C_{P,L}-C_{V,L}$ scales as $K$ and $k_V-k_P$ as $K^{-1}$, so that $\Delta_L$ remains finite while the stiffness difference vanishes.
This check therefore requires resolving a relative stiffness difference of the order of the ratio of the elastic modulus to $K$, typically $\lesssim10^{-3}$ for rubbers.
Second, the sign of $\Delta_L$ is not fixed by stability: $\Delta_L$ is proportional to the product $A_{TV}A_{VL}$ of two distinct cross responses, whereas the classical difference $C_P-C_V$ [Eq.~(\ref{Eq:Mayer1})] is proportional to the square of a single one.
The sign of $\Delta_L$ is that of $s$, i.e., for $\beta_L>0$, that of the strain-induced dilation $(\partial V/\partial L)_{T,P}$.
This distinction underlies the reinterpretation of thermoelastic inversion in Sec.~\ref{Sect.5}.

No approximation has been made in this section.
Equations~(\ref{Eq:Shen}), (\ref{Eq:DeltaLV}), and (\ref{Eq:CdiffL})--(\ref{Eq:closure}) are exact thermodynamic identities that require no assumption on the zero-force states, whereas Eqs.~(\ref{Eq:L0_isotropic})--(\ref{Eq:fS_equiv}), (\ref{Eq:DeltaalphaV}), and (\ref{Eq:Delta_diff}) rest on the assumed isotropy of the zero-force expansion and are exact under that assumption.
The mechanically incompressible limit, commonly invoked for rubbers and gels, is introduced in Sec.~\ref{Sect.3}.

\section{Entropic and energetic contributions from isobaric data}
\label{Sect.3}

In this section, we rewrite the thermoelastic corrections $\Delta_L$ and $\Delta_\alpha$ in a form suitable for the analysis of isobaric data.
The right-hand side of Eq.~(\ref{Eq:Shen}) involves the pressure coefficient of the force, $(\partial f/\partial P)_{T,L}$, whose measurement requires dedicated high-pressure apparatus~\cite{Allen1963}.
Moreover, rubbers and polymer gels of fixed composition are nearly incompressible, i.e., the isothermal bulk modulus $K$ is large: since $(\partial f/\partial P)_{T,L}=-(V/K)(\partial f/\partial V)_{T,L}$, the pressure coefficient is suppressed by $1/K$, and Eq.~(\ref{Eq:Shen}) becomes the product of a large modulus and a small derivative that is difficult to resolve.
We therefore collect the required constitutive information in a single dimensionless quantity that remains finite in the incompressible limit, and express the remainder through quantities measured under isobaric conditions.

\subsection{Volume exponent and working formulas}

The constitutive information required by both corrections is contained in the volume exponent of the force at fixed $\alpha$,
\begin{equation}
\zeta=\zeta(T,V,\alpha)\equiv\frac{V}{f}\left(\frac{\partial f}{\partial V}\right)_{T,\alpha}
\quad\text{for}\quad f\neq0,
\label{Eq:def_gamma}
\end{equation}
so that $f\propto V^{\zeta}$ locally at fixed $T$ and $\alpha$, in both extension and compression.
[In the notation of Roe~\cite{Roe1966}, $\zeta=\tfrac13(\partial\ln f/\partial\ln V^{1/3})_{T,\alpha}$.]
Equations~(\ref{Eq:DeltaalphaV}) and (\ref{Eq:Delta_diff}) then give
\begin{equation}
\Delta_\alpha=-\beta_\alpha T\zeta f,\qquad
\Delta_L=\beta_\alpha T\left(\frac{Lk_P}{3}-\zeta f\right).
\label{Eq:Delta_gamma}
\end{equation}
These relations involve no incompressibility approximation.
Besides $\zeta$, they contain only $\beta_\alpha$ and the isobaric tangent stiffness $k_P$.

Since $f_E=f-f_S$, the energetic fraction $f_E/f$ follows from isobaric data at fixed $\alpha$ as
\begin{equation}
\frac{f_E}{f}
=1-\frac{T}{f}\left(\frac{\partial f}{\partial T}\right)_{P,\alpha}
+\beta_\alpha T\zeta
\quad\text{for}\quad f\neq0,
\label{Eq:working_alpha}
\end{equation}
and the energetic contribution follows from isobaric data at fixed length as
\begin{equation}
f_E
=f-T\left(\frac{\partial f}{\partial T}\right)_{P,L}
-\frac{\beta_\alpha T\lambda}{3}\left(\frac{\partial f}{\partial\lambda}\right)_{T,P}
+\beta_\alpha T\zeta f,
\label{Eq:working_L}
\end{equation}
where we have used $Lk_P=\lambda(\partial f/\partial\lambda)_{T,P}$.
The third term of Eq.~(\ref{Eq:working_L}) accounts for the thermal expansion of the natural length [Eq.~(\ref{Eq:Delta_diff})] and is determined by the isobaric force--stretch curve.
The last term, common to both protocols, is the volume correction.
Per unit force, it reduces to the classical value $\beta_\alpha T/3$~\cite{Flory-Ciferri-Hoeve1960,Flory1961,Ciferri1961} for $\zeta=1/3$.
Because $\zeta$ enters linearly, an uncertainty $\delta\zeta$ changes the energetic fraction by $\beta_\alpha T\,\delta\zeta$, and, when $\beta_\alpha$ and $\zeta$ are independent of stretch, the volume correction cancels from the difference between the energetic fractions at two stretch ratios.

For $\beta_\alpha>0$ and $f>0$, $\Delta_\alpha$ has the sign of $-\zeta$, and $\Delta_L$ is positive if and only if $\zeta<\tfrac13(\partial\ln f/\partial\ln\lambda)_{T,P}$.
Because $f$ vanishes at $\alpha=1$ for all $(T,V)$, the product $\zeta f=V(\partial f/\partial V)_{T,\alpha}$ vanishes at zero force, where Eq.~(\ref{Eq:Delta_gamma}) remains valid with $\Delta_\alpha=0$.
Furthermore, $\zeta$ is independent of $\alpha$ if and only if the force factorizes as $f=g(T,V)\,\phi(T,\alpha)$.

\subsection{Determination of the volume exponent}

Isobaric force measurements do not determine $\zeta$, which must be supplied by a constitutive model (Sec.~\ref{Sect.4}) or by an independent measurement of the volume response.
Equation~(\ref{eq:alpha_to_lambda}) gives $V(\partial f/\partial V)_{T,L}=\zeta f-Lk_V/3$, which, with $(\partial V/\partial L)_{T,P}=-(V/K)(\partial f/\partial V)_{T,L}$ (Sec.~\ref{sec:2D}), yields
\begin{equation}
\left(\frac{\partial V}{\partial L}\right)_{T,P}
=\frac{1}{K}\left(\frac{Lk_V}{3}-\zeta f\right).
\label{Eq:dilation_gamma}
\end{equation}
The volume exponent $\zeta$ thus follows from the strain-induced volume dilation, given $K$ and the isobaric stiffness [$k_V=k_P+(K/V)(\partial V/\partial L)_{T,P}^{2}$ by Eq.~(\ref{Eq:kdiff})], or equivalently from the pressure coefficient of the force, by the Maxwell relation $(\partial V/\partial L)_{T,P}=(\partial f/\partial P)_{T,L}$.
In the small-strain limit of an elastically isotropic solid, $f\simeq3G\,[V/L(T,V,0)]\,(\alpha-1)$, where $G$ is the shear modulus of the unloaded specimen, and therefore $\zeta\to2/3+(\partial\ln G/\partial\ln V)_T=2/3-K_0(\partial\ln G/\partial P)_T$, with the volume varied at fixed composition and zero force.
In this limit, $\zeta$ is thus also accessible through the pressure dependence of the shear modulus.
Here, $K_0\equiv-V(\partial P/\partial V)_{T,f=0}=K-G/3$ is the ordinary bulk modulus of the unloaded specimen, smaller than the fixed-length modulus $K$.
Earlier formulations~\cite{Flory1961,Shen1968,Shen1975,Ogden1987} carry the same information in the Elliott--Lippmann anisotropy factor~\cite{Elliott1945}, $\mu\equiv(3V/L)(\partial L/\partial V)_{T,f}=1-3\zeta f/(Lk_V)$.

With Eq.~(\ref{Eq:DeltaLV}), the fixed-length correction takes the equivalent form $\Delta_L=\beta_LT(Lk_V/3-\zeta f)=\beta_LTK(\partial V/\partial L)_{T,P}$, so that, for $\beta_L>0$, its sign is that of the dilation.
Since $-T(\partial f/\partial T)_{P,L}=T(\partial S/\partial L)_{T,P}$, the correction $\Delta_L=T(\partial S/\partial V)_{T,L}(\partial V/\partial L)_{T,P}$ is the heat absorbed by the strain-induced dilation per unit extension.

\subsection{Mechanically incompressible limit}

In the mechanically incompressible limit, the volume change induced by mechanical loading is neglected, while the volume still varies with temperature through thermal expansion.
In this limit, the volume is independent of the applied force, $V(T,P,f)\simeq V(T,P,0)$, and the volume ratio $Q\equiv V/V_0$ used in Sec.~\ref{Sect.4} depends only on temperature at fixed pressure.
Moreover, $\alpha$ coincides with the experimental stretch $L/\bar L(T,P)$ [Eq.~(\ref{Eq:def_Lbar})], and $\beta_\alpha$ reduces to the thermal expansion coefficient of the unloaded specimen, which is the quantity usually measured.
The two thermal expansion coefficients are related exactly by $\beta_L=\beta_\alpha\{1-[L/(3V)](\partial V/\partial L)_{T,P}\}$, which follows from their definitions and Eq.~(\ref{eq:alpha_to_lambda}).
Both the load-induced relative volume change $[L/(3V)](\partial V/\partial L)_{T,P}$ and the relative stiffness difference $(k_V-k_P)/k_V$ are of order $G/K$, so that, to leading order,
\begin{equation}
\beta_L\simeq\beta_\alpha,
\label{Eq:beta_approx}
\end{equation}
consistent with the observation that $\beta_L$ of natural rubber is independent of the extension ratio within experimental error~\cite{Allen1963}.
We adopt this limit for the examples with $Q=Q(T)$ in Sec.~\ref{Sect.5} and for the reanalysis in Sec.~\ref{Sect.6}.
It applies away from constitutive singularities, such as a finite-extensibility limit, over ranges where the load-induced volume change and the relative stiffness difference remain small.
The exact identities of Sec.~\ref{Sect.2} and of the present section do not require it.

\section{Explicit formulas for representative constitutive models}
\label{Sect.4}

\begin{figure}[htb]
\begin{center}
\includegraphics[width=0.8\linewidth]{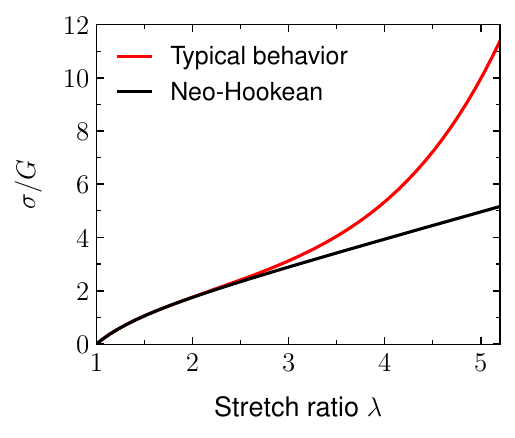}
\caption{
Schematic comparison between the neo-Hookean model and a typical nonlinear elastic response.
Here, $\sigma$ and $G$ denote the engineering stress and the shear modulus, respectively.
The red curve represents typical behavior observed in rubber elasticity experiments.
The black curve shows the neo-Hookean model, $W^{\mathrm{NH}}=C_{10}(I_1-3)$.
The neo-Hookean model captures the small-deformation regime well but deviates significantly at large strains.
}\label{Fig:Schem}
\end{center}
\end{figure}

Just as substituting the ideal-gas equation of state into Mayer's relation yields $C_P-C_V=nR$, explicit forms of $\Delta_L$, $\Delta_\alpha$, and $\zeta$ follow once the strain energy density function $W$, including its volume dependence, is specified.
In this section, we first construct the left Cauchy--Green deformation tensor for uniaxial deformation and express $\Delta_L$, $\Delta_\alpha$, and $\zeta$ in terms of $W$.
We then evaluate them for the neo-Hookean model and three extensions to large deformations (Fig.~\ref{Fig:Schem}).

\subsection{Strain invariants and volume dependence of the strain energy}
\label{sec:4A}

We take the undeformed specimen at $(T_0,P_0)$, with volume $V_0$ and length $L_0$, as the reference state, and assume a homogeneous uniaxial state with equal transverse stretches and no elastic hysteresis.
The deformation gradient from the reference state to a state of volume $V$ and length $L$ is then fixed by the volume ratio $Q\equiv V/V_0$ and the axial stretch $\lambda=L/L_0$ alone:
\begin{equation}
\begin{split}
\mathbf{F}&=\mathrm{diag}\!\left(\sqrt{Q/\lambda},\,\sqrt{Q/\lambda},\,\lambda\right)\\
&=Q^{1/3}\,\mathrm{diag}\!\left(\alpha^{-1/2},\,\alpha^{-1/2},\,\alpha\right),
\end{split}
\label{Eq:F_uniaxial}
\end{equation}
where the third axis is the loading direction, $\det \mathbf{F}=Q$, and the second form follows from $\lambda=Q^{1/3}\alpha$ [Eq.~(\ref{eq:alpha_to_lambda})].
Equation~(\ref{Eq:F_uniaxial}) is a geometric identity and holds irrespective of the origin of the volume change.
Its second form is a multiplicative decomposition into a spherical part $Q^{1/3}\mathbf{1}$, where $\mathbf{1}$ is the identity tensor, and an isochoric part, which commute because the spherical part is proportional to $\mathbf{1}$.
In the mechanically incompressible limit of Sec.~\ref{Sect.3}, the two parts correspond to two elementary processes: heating from $T_0$ to $T$ at zero force and fixed pressure $P_0$, the pressure of the measurements, whose deformation gradient is the spherical part [Eq.~(\ref{Eq:L0_isotropic})], and isothermal stretching by $\alpha$ at $P_0$, whose deformation gradient is the isochoric part.
In general, $Q$ also contains the volume change of the second process.

The left Cauchy--Green deformation tensor $\mathbf{B}=\mathbf{F}\mathbf{F}^{\mathsf{T}}$ is
\begin{equation}
\mathbf{B}=
\begin{pmatrix}
Q^{2/3}\alpha^{-1}&0 & 0 \\
 0&Q^{2/3}\alpha^{-1} & 0 \\
 0&0 & Q^{2/3}\alpha^2
\end{pmatrix},
\label{Eq:B_uniaxial}
\end{equation}
with principal invariants
$I_{1}\equiv\mathrm{tr}(\mathbf{B})=Q^{2/3}\left(\alpha^{2}+2\alpha^{-1}\right)=\lambda^{2}+2Q/\lambda$, 
$I_2\equiv\tfrac{1}{2}[(\mathrm{tr}\,\mathbf{B})^{2}-\mathrm{tr}(\mathbf{B}^{2})]=Q^{4/3}\left(2\alpha+\alpha^{-2}\right)$, 
and $I_3\equiv\det(\mathbf{B})=Q^2$.

The geometric relations above fix the invariants but not how the elastic energy depends on the volume.
That choice, which the model names alone do not determine, is a constitutive assumption rather than a change of variables~\cite{Ogden1987}.
In the examples of Sec.~\ref{sec:4C}, we take $W=W(T,I_1,I_2)$ in the total invariants, with coefficients depending only on $T$.
The same model can be written in the reduced invariants $\bar{I}_1\equiv I_1I_3^{-1/3}$ and $\bar{I}_2\equiv I_2I_3^{-2/3}$, standard in isothermal computational mechanics, provided the induced $Q$ dependence of the coefficients is retained.
For example, $C_{10}(I_1-3)=C_{10}Q^{2/3}(\bar{I}_1-3)$ up to a term that depends only on $Q$ and does not contribute to the force.
Omitting that dependence defines a different model.
In terms of the volume exponent $\zeta$ [Eq.~(\ref{Eq:def_gamma})], a strain energy of the form $Q^{p}\Phi(T,\alpha)$ gives $\zeta=p-1/3$: the neo-Hookean model corresponds to $\zeta=1/3$ in the total invariants ($p=\tfrac23$) and to $\zeta=-1/3$ in the reduced invariants with volume-independent coefficients ($p=0$), so that even the sign of $\Delta_\alpha=-\beta_\alpha T\zeta f$ [Eq.~(\ref{Eq:Delta_gamma})] is reversed.
We adopt the total-invariant form, which underlies the classical treatment of rubber thermoelasticity: it reproduces the equation of state of the Gaussian affine network~\cite{Flory1953,Treloar1975} and recovers the classical corrections as a consistency check~\cite{Flory-Ciferri-Hoeve1960,Flory1961,Ciferri1961,Mark1976,Creasy1980}.

This convention can be tested against the strain-induced dilation (Appendix~\ref{App.Z}).
For natural rubber at $1.2\lesssim\lambda\lesssim2.1$, the dilation~\cite{Allen1963,Roe1966} and the pressure coefficient of the force~\cite{Allen1971} give $\zeta$ between $-0.2$ and $0.2$, in accord with the conclusion of Gee~\cite{Gee1987} that the classical fixed-length correction overestimates the energetic fraction of natural rubber by about $0.06$.
These values lie well below those given by the $I_2$ term in the total invariants.
Those for the specimen of Ref.~\cite{Allen1963} are close to the values given by the same stress--stretch curve represented by $W(T,I_1)$, and those of Ref.~\cite{Allen1971} are lower.

\subsection{Thermoelastic corrections in terms of the strain energy density function}

In this subsection, we express $\Delta_L$, $\Delta_\alpha$, and $\zeta$ in terms of the strain energy density function $W$, the strain-dependent part of the Helmholtz free energy per unit reference volume:
\begin{equation}
A(T,V,L)=V_0W(T,V,L)+A_{*}(T,V),
\label{Eq:A_decomp}
\end{equation}
where $A_{*}(T,V)$ collects all contributions independent of $L$.
Such terms do not contribute to $f=(\partial A/\partial L)_{T,V}$.
They enter $\Delta_L$ and $\Delta_\alpha$ only through the equation of state, i.e., through $V$, $\beta_L$, and $\beta_\alpha$, which are taken from experiment.
Frame indifference and isotropy allow $W$ to be expressed in terms of $I_1$, $I_2$, and $I_3$.
Because $I_3=Q^2$ is independent of $L$, any additive term of $W$ that depends only on $I_3$ belongs to $A_{*}$.

Let $\mathcal{W}(T,Q,\alpha)$ denote $W$ expressed in the variables $(T,Q,\alpha)$, and let subscripts on $\mathcal{W}$ denote partial derivatives with respect to these variables, the others being held fixed.
For example, $\mathcal{W}_{\alpha Q}\equiv\partial^2\mathcal{W}/\partial\alpha\,\partial Q$.
Since $L=\alpha L_0Q^{1/3}$, the force is
\begin{equation}
f=\left(\frac{\partial A}{\partial L}\right)_{T,V}
=\frac{V_0}{L_0}\,Q^{-1/3}\mathcal{W}_\alpha,
\label{Eq:f_X}
\end{equation}
and, because fixing $(V,L)$ fixes $(Q,\alpha)$, the intrinsic contributions [Eq.~(\ref{Eq:VFix})] are
\begin{equation}
f_S=\frac{TV_0}{L_0}\,Q^{-1/3}\mathcal{W}_{\alpha T},\quad
f_E=\frac{V_0}{L_0}\,Q^{-1/3}\left(\mathcal{W}_\alpha-T\mathcal{W}_{\alpha T}\right).
\label{Eq:fS_X}
\end{equation}
Using $V(\partial/\partial V)_{T,L}=Q(\partial/\partial Q)_{T,\alpha}-(\alpha/3)(\partial/\partial\alpha)_{T,Q}$ and $V(\partial/\partial V)_{T,\alpha}=Q(\partial/\partial Q)_{T,\alpha}$, 
Eqs.~(\ref{Eq:DeltaLV}) and (\ref{Eq:DeltaalphaV}) become
\begin{equation}
\Delta_L=\frac{\beta_L TV_0}{3L_0}\,Q^{-1/3}\left(\mathcal{W}_\alpha+\alpha \mathcal{W}_{\alpha\alpha}-3Q\mathcal{W}_{\alpha Q}\right)
\label{Eq:DeltaL_W}
\end{equation}
and
\begin{equation}
\Delta_\alpha=\frac{\beta_\alpha TV_0}{3L_0}\,Q^{-1/3}\left(\mathcal{W}_{\alpha}-3Q\mathcal{W}_{\alpha Q}\right),
\label{Eq:Deltaalpha_W}
\end{equation}
and Eq.~(\ref{Eq:def_gamma}) becomes
\begin{equation}
\zeta=\frac{Q\,\mathcal{W}_{\alpha Q}}{\mathcal{W}_\alpha}-\frac{1}{3}
\qquad\text{for}\quad f\neq0,
\label{Eq:gamma_W}
\end{equation}
which gives $\zeta=p-1/3$ for $\mathcal{W}=Q^{p}\Phi(T,\alpha)$.
In these expressions, $Q$ and $\alpha$ are treated as independent variables, and the equilibrium volume at the pressure of interest is substituted only after differentiation.
Equations~(\ref{Eq:f_X})--(\ref{Eq:gamma_W}) are exact for an arbitrary $\mathcal{W}$, including a coupling between $I_3$ and $(I_1,I_2)$.
For $W(T,I_1,I_2)$, the derivatives of $\mathcal{W}$ follow from the chain rule with
$(\partial I_1/\partial\alpha)_{Q}=2Q^{2/3}(\alpha-\alpha^{-2})$,
$(\partial I_2/\partial\alpha)_{Q}=2Q^{4/3}(1-\alpha^{-3})$,
$Q(\partial I_1/\partial Q)_{\alpha}=\tfrac{2}{3}I_1$, and
$Q(\partial I_2/\partial Q)_{\alpha}=\tfrac{4}{3}I_2$.

Neither correction involves division by $f$: both remain finite at $f=0$ whenever the first and second derivatives of $W$ are finite.
Constitutive singularities, such as a finite-extensibility limit, are excluded from this statement.
Equation~(\ref{Eq:DeltaL_W}) is the form $\Delta_L=\beta_LT(Lk_V/3-\zeta f)$ given in Sec.~\ref{Sect.3}, with $Lk_V=(V_0/L_0)Q^{-1/3}\alpha\mathcal{W}_{\alpha\alpha}$.
It is equivalent to the second relation of Eq.~(\ref{Eq:Delta_gamma}) by the exact relation between $\beta_L$ and $\beta_\alpha$ (Sec.~\ref{Sect.3}) and Eq.~(\ref{Eq:kdiff}).

\subsection{Neo-Hookean, Mooney--Rivlin, Yeoh, and Gent models}
\label{sec:4C}

In this subsection, we evaluate Eqs.~(\ref{Eq:DeltaL_W})--(\ref{Eq:gamma_W}) for four representative strain energy density functions within the class $W=W(T,I_1,I_2)$ of Sec.~\ref{sec:4A}.
The resulting expressions are exact when $Q$ is evaluated at the actual state; in the mechanically incompressible limit of Sec.~\ref{Sect.3}, $\beta_L$ is replaced by $\beta_\alpha$ [Eq.~(\ref{Eq:beta_approx})] and $Q$ by its zero-force value $V(T,P_0,0)/V_0$.

From a thermodynamic standpoint, $W$ need not be derived from a microscopic model but can be determined phenomenologically from stress--strain data.
Within this class, it is commonly represented by the polynomial expansion
\begin{equation}
W(T,I_1,I_2)=\sum_{i+j\geq1}C_{ij}(T)(I_1-3)^i(I_2-3)^j,
\label{Eq:W_expansion}
\end{equation}
where the coefficients $C_{ij}(T)$ are determined experimentally.
The constant term $C_{00}$ is independent of $L$ and belongs to $A_*$.
Hereafter, we abbreviate $C_{ij}(T)$ as $C_{ij}$, with the temperature dependence retained throughout.

Three of the four models considered below depend on $I_1$ only.
For this class, $W=W(T,I_1)$, with $W_1\equiv(\partial W/\partial I_1)_T$ and $W_{11}\equiv(\partial^2W/\partial I_1^2)_T$, Eqs.~(\ref{Eq:f_X}), (\ref{Eq:DeltaL_W}), and (\ref{Eq:Deltaalpha_W}) reduce to
\begin{equation}
f=\frac{2V_0}{L_0}\left(\lambda-\frac{Q}{\lambda^{2}}\right)W_1,
\label{Eq:f_I1}
\end{equation}
\begin{equation}
\Delta_L=\frac{2\beta_L TQV_0}{L_0\lambda^{2}}
\left[W_1-\frac{2(\lambda^{3}-Q)}{\lambda}W_{11}\right],
\label{Eq:DeltaL_I1}
\end{equation}
and
\begin{equation}
\Delta_\alpha=-\frac{2\beta_\alpha TV_0}{3L_0}\left(\lambda-\frac{Q}{\lambda^{2}}\right)
\left(W_1+2I_1W_{11}\right).
\label{Eq:Deltaalpha_I1}
\end{equation}
Comparison of Eq.~(\ref{Eq:Deltaalpha_I1}) with Eqs.~(\ref{Eq:Delta_gamma}) and (\ref{Eq:f_I1}) gives the volume exponent of this class,
\begin{equation}
\zeta=\frac13+\frac{2I_1W_{11}}{3W_1}.
\label{Eq:gamma_I1}
\end{equation}
Since $W_1$ is proportional to $f/(\lambda-Q/\lambda^{2})$ [Eq.~(\ref{Eq:f_I1})], Eq.~(\ref{Eq:gamma_I1}) can be written as
\begin{equation}
\zeta=\frac13+\frac23\left[\frac{\partial}{\partial\ln I_1}\ln\frac{f}{\lambda-Q/\lambda^{2}}\right]_{T,Q}.
\label{Eq:gamma_reduced}
\end{equation}
Within this class, $\zeta$ is thus determined by the isothermal force--stretch curve, through the stretch dependence of $W_1$.
For $W_1>0$, $\zeta$ exceeds $1/3$ where $W$ is convex in $I_1$, i.e., where the material stiffens relative to the neo-Hookean form, and falls below $1/3$ where $W$ is concave.
The fixed-length correction takes an equally compact form.
With the reduced force $R\equiv f/(\lambda-Q/\lambda^{2})$, which is proportional to $W_1$, Eqs.~(\ref{Eq:f_I1}) and (\ref{Eq:DeltaL_I1}) give
\begin{equation}
\begin{split}
\Delta_L&=-\beta_LTQ\left[\frac{\partial(R/\lambda)}{\partial\lambda}\right]_{T,Q}\\
&=\frac{\beta_LTf}{\alpha^{3}-1}\left[1-\left(\frac{\partial\ln R}{\partial\ln\lambda}\right)_{T,Q}\right].
\end{split}
\label{Eq:DeltaL_reduced}
\end{equation}
The classical correction for Gaussian networks~\cite{Flory-Ciferri-Hoeve1960,Flory1961,Ciferri1961}, $\beta_LTf/(\alpha^{3}-1)$, is thus multiplied by a factor fixed by the slope of the reduced force: for $\beta_L\neq0$, the correction changes sign where $R/\lambda$ is stationary, whereas $\zeta=1/3$ where $R$ is stationary.

The neo-Hookean model retains only the leading term of Eq.~(\ref{Eq:W_expansion}),
\begin{equation}
W^{\mathrm{NH}}(T, I_1)=C_{10}(I_1-3),
\label{Eq:NH}
\end{equation}
for which Eqs.~(\ref{Eq:f_I1})--(\ref{Eq:Deltaalpha_I1}) give
\begin{equation}
f^{\mathrm{NH}}=\frac{2C_{10}V_0}{L_0}\left(\lambda-\frac{Q}{\lambda^{2}}\right),
\label{Eq:f_NH}
\end{equation}
\begin{equation}
\Delta_L^{\mathrm{NH}}=\frac{2C_{10}V_0}{L_0}\,\frac{\beta_L TQ}{\lambda^{2}},
\label{Eq:DeltaL_NH}
\end{equation}
and
\begin{equation}
\Delta_\alpha^{\mathrm{NH}}=-\frac{\beta_\alpha T}{3}f^{\mathrm{NH}}.
\label{Eq:Deltaalpha_NH}
\end{equation}

The neo-Hookean model thus has a constant volume exponent, $\zeta=1/3$.
For $C_{10}>0$ and $\beta_L>0$, $\Delta_L^{\mathrm{NH}}$ is positive at every deformation.
The corresponding corrections per unit force ($f\neq0$), $\Delta_L^{\mathrm{NH}}/f=\beta_L TQ/(\lambda^3-Q)$ and $\Delta_\alpha^{\mathrm{NH}}/f=-\beta_\alpha T/3$, coincide in the incompressible limit with those derived from microscopic models assuming Gaussian chains and affine deformation~\cite{Flory-Ciferri-Hoeve1960,Flory1961,Ciferri1961,Mark1976}.
The conventional microscopic treatment is thus recovered as the special case $W=W^{\mathrm{NH}}$ of our framework, in accord with the phenomenological derivation of Creasy~\cite{Creasy1980}.
This correction has also been applied to polymer gels~\cite{Aoyama2023}, for which these microscopic assumptions need not hold.
In our framework, it is a macroscopic constitutive assumption, $\zeta=1/3$, that can be tested through the dilation [Eq.~(\ref{Eq:dilation_gamma})].

As illustrated in Fig.~\ref{Fig:Schem}, the neo-Hookean model captures the small-deformation regime (typically up to $\lambda\approx 2$ for unfilled rubbers) but deviates significantly at large strains, where higher-order terms in Eq.~(\ref{Eq:W_expansion}) are required.
We therefore evaluate $\Delta_L$, $\Delta_\alpha$, and $\zeta$ for three widely used nonlinear models, each of which contains the neo-Hookean model as a special case.

The Mooney--Rivlin model~\cite{Mooney1940,Rivlin1948} retains the two terms of Eq.~(\ref{Eq:W_expansion}) that are linear in the invariants,
\begin{equation}
W^{\mathrm{MR}}(T,I_1,I_2)=C_{10}(I_1-3)+C_{01}(I_2-3),
\label{Eq:WMR}
\end{equation}
for which Eq.~(\ref{Eq:f_X}) gives $f^{\mathrm{MR}}=(2V_0/L_0)(\lambda-Q/\lambda^{2})(C_{10}+C_{01}Q/\lambda)$, and Eqs.~(\ref{Eq:DeltaL_W}) and (\ref{Eq:Deltaalpha_W}) give
\begin{equation}
\Delta_L^{\mathrm{MR}}=\frac{2\beta_L TQV_0}{L_0\lambda^{3}}\left(C_{10}\lambda+2C_{01}Q-C_{01}\lambda^{3}\right)
\label{Eq:DeltaL_MR}
\end{equation}
and
\begin{equation}
\Delta_\alpha^{\mathrm{MR}}=-\frac{2\beta_\alpha TV_0}{3L_0}\left(\lambda-\frac{Q}{\lambda^{2}}\right)
\left(C_{10}+\frac{3C_{01}Q}{\lambda}\right).
\label{Eq:Deltaalpha_MR}
\end{equation}
The volume exponent, $\zeta=(C_{10}\lambda+3C_{01}Q)/[3(C_{10}\lambda+C_{01}Q)]$, is the average of the exponents of the two terms, $1/3$ and $1$, weighted by their contributions to the force.
For $C_{10}>0$ and $C_{01}>0$, it decreases monotonically with $\lambda$, from $1$ in the limit of strong compression ($\lambda\to 0$) to the neo-Hookean value $1/3$ in the limit of large extension ($\lambda\to\infty$). 
Setting $C_{01}=0$ recovers the neo-Hookean results [Eqs.~(\ref{Eq:DeltaL_NH}) and (\ref{Eq:Deltaalpha_NH})].
For $C_{01}>0$ and $\beta_L\neq0$, $\Delta_L^{\mathrm{MR}}$ changes sign at the stretch $\lambda_c$ determined by $r=\lambda_c/(\lambda_c^{3}-2Q)$, where $r\equiv C_{01}/C_{10}$, i.e., $\lambda_c=3.26$, $1.77$, and $1.52$ for $r=0.1$, $0.5$, and $1$ at $Q=1$.
The sign of the fixed-length correction at finite strain is thus a constitutive property (Sec.~\ref{Sect.5}).
Finite-deformation thermoelastic analyses based on the Mooney--Rivlin form were given in Refs.~\cite{Shen1970,Shen1975} and references therein, with the reference state taken at the current temperature.
Equations~(\ref{Eq:DeltaL_MR}) and (\ref{Eq:Deltaalpha_MR}) are the corresponding corrections for the fixed-reference convention and volume dependence adopted here.
The value of $r$ and the volume dependence of the $I_2$ term are compared with the dilation of natural rubber in Appendix~\ref{App.Z}.

The Yeoh model~\cite{Yeoh1993} retains the terms of Eq.~(\ref{Eq:W_expansion}) that depend on $I_1$ only.
We consider its form of general order $N$,
\begin{equation}
W^{\mathrm{Y}}(T,I_1)=\sum_{i=1}^{N}C_{i0}(I_1-3)^i,
\label{Eq:WY}
\end{equation}
of which the original Yeoh model is the case $N=3$.
With $J_1\equiv I_1-3=(\lambda^3-3\lambda+2Q)/\lambda$,
\begin{equation}
W_1=\sum_{i=1}^{N}iC_{i0}J_1^{\,i-1},
\end{equation}
and
\begin{equation}
W_{11}=\sum_{i=2}^{N}i(i-1)C_{i0}J_1^{\,i-2},
\label{Eq:WY_derivs}
\end{equation}
so that $f^{\mathrm{Y}}$ follows from Eq.~(\ref{Eq:f_I1}).
Equations~(\ref{Eq:DeltaL_I1}) and (\ref{Eq:Deltaalpha_I1}) give
\begin{widetext}
\begin{equation}
\begin{split}
\Delta_L^{\mathrm{Y}}={}&\frac{2\beta_L TQV_0}{L_0\lambda^{2}}
\biggl\{C_{10}+\sum_{i=2}^{N}iC_{i0}J_1^{\,i-2}
\biggl[J_1-\frac{2(i-1)(\lambda^{3}-Q)}{\lambda}\biggr]\biggr\}
\end{split}
\label{Eq:DeltaL_Y}
\end{equation}
and
\begin{equation}
\begin{split}
\Delta_\alpha^{\mathrm{Y}}={}&-\frac{2\beta_\alpha TV_0}{3L_0}\left(\lambda-\frac{Q}{\lambda^{2}}\right)
\biggl\{C_{10}+\sum_{i=2}^{N}iC_{i0}J_1^{\,i-2}
\bigl[(2i-1)J_1+6(i-1)\bigr]\biggr\}.
\end{split}
\label{Eq:Deltaalpha_Y}
\end{equation}
\end{widetext}
The volume exponent follows from Eqs.~(\ref{Eq:gamma_I1}) and (\ref{Eq:WY_derivs}).
In the undeformed limit at $Q=1$, $\zeta\to 1/3 + 4C_{20}/C_{10}$, which differs from the neo-Hookean value whenever $C_{20}\neq0$.
Setting $N=1$ recovers the neo-Hookean results [Eqs.~(\ref{Eq:DeltaL_NH}) and (\ref{Eq:Deltaalpha_NH})].

The Gent model~\cite{Gent1996} incorporates the finite extensibility of the network chains through the strain energy density function
\begin{equation}
W^{\mathrm{G}}(T,I_1)=-\frac{GJ_m}{2}\ln\left(1-\frac{J_1}{J_m}\right)
\quad \text{for}\quad J_1<J_m,
\label{Eq:WG}
\end{equation}
where $G(T)>0$ equals the infinitesimal shear modulus at $Q=1$ and $J_m(T)>0$ is the upper bound of $J_1$.
Its expansion in powers of $J_1/J_m$ has the form of Eq.~(\ref{Eq:WY}) with $N\to\infty$ and $C_{i0}=G/(2iJ_m^{\,i-1})$.
The corrections involve $G(T)$ and $J_m(T)$ evaluated at the state of interest, but not their temperature derivatives, because the required volume derivatives are isothermal.
Since $W_{11}=W_1/(J_m-J_1)$, Eqs.~(\ref{Eq:DeltaL_I1}) and (\ref{Eq:Deltaalpha_I1}) give
\begin{equation}
\Delta_L^{\mathrm{G}}=\frac{GV_0}{L_0}\,
\frac{\beta_L TQ\,J_m\left(J_m+3-3\lambda^{2}\right)}
{\left[\lambda\left(J_m-J_1\right)\right]^{2}}
\label{Eq:DeltaL_G}
\end{equation}
and
\begin{equation}
\Delta_\alpha^{\mathrm{G}}=-\frac{\beta_\alpha TGJ_mV_0}{3L_0}
\left(\lambda-\frac{Q}{\lambda^{2}}\right)
\frac{J_m+J_1+6}{\left(J_m-J_1\right)^{2}}.
\label{Eq:Deltaalpha_G}
\end{equation}
The volume exponent, $\zeta=(J_m+J_1+6)/[3(J_m-J_1)]$, increases monotonically with $J_1$ from $(J_m+6)/(3J_m)$ at $J_1=0$ and diverges as $J_1\to J_m$.
In the limit $J_m\to\infty$ at fixed deformation, with $G=2C_{10}$, Eqs.~(\ref{Eq:DeltaL_G}) and (\ref{Eq:Deltaalpha_G}) recover the neo-Hookean results [Eqs.~(\ref{Eq:DeltaL_NH}) and (\ref{Eq:Deltaalpha_NH})].
For $\beta_L\neq0$, $\Delta_L^{\mathrm{G}}$ changes sign at $\lambda_c=\sqrt{1+J_m/3}$, independently of $Q$.
Provided that the zero-force state is admissible ($3Q^{2/3}<J_m+3$), this zero lies on the tensile branch below the extensibility limit $J_1=J_m$.

The sign reversals admit a direct physical interpretation.
As shown in Sec.~\ref{Sect.3}, the sign of $\Delta_L$ coincides, for $\beta_L>0$, with that of the strain-induced volume dilation $(\partial V/\partial L)_{T,P}$.
The reversals predicted by the Mooney--Rivlin, Yeoh, and Gent models thus correspond to a reversal of the dilation.
For the Mooney--Rivlin model with $r>1/3$, the reversal lies at $\lambda_c<2$, within the range of the available dilation data, where the measured dilation remains positive (Appendix~\ref{App.Z}).
For the Yeoh and Gent representations of the data analyzed in Sec.~\ref{Sect.6}, the reversals lie at $\lambda_c\simeq 4.35$ and $5.3$, beyond the range of the available dilation data ($\lambda\lesssim2$), and can be examined by dilatometric measurements at larger stretches.

\section{Reinterpretation of thermoelastic inversion}
\label{Sect.5}

In this section, we reinterpret thermoelastic inversion as a direct consequence of the isobaric-to-isochoric transformation.
Thermoelastic inversion, a classical observation in rubber thermoelasticity, refers to a decrease in tensile force with increasing temperature at constant pressure and fixed length at small extensions: the isobaric force--temperature coefficient $(\partial f/\partial T)_{P,L}$ (hereafter, the isobaric coefficient) is negative there.
Since the apparent entropic elasticity is $T(\partial f/\partial T)_{P,L}=f_S-\Delta_L$, the inversion occurs where $f_S<\Delta_L$.
For a nonnegative entropic contribution, $f_S\geq0$, a necessary condition is therefore
\begin{equation}
\Delta_L>0,
\label{Eq:All_ineq}
\end{equation}
which is also sufficient in the undeformed state ($\alpha=1$, $f=0$), where $f_S$ vanishes.
We show below that inequality~(\ref{Eq:All_ineq}) holds exactly there for $\beta_\alpha>0$ and a positive isobaric tangent stiffness $k_P$, the latter ensured by thermodynamic stability (Sec.~\ref{sec:2D}), without invoking the incompressible limit or any constitutive model.
The negative sign of the isobaric coefficient requires only $k_P>0$ and a positive longitudinal thermal expansion of the unloaded specimen.
By continuity, the inversion then persists in a neighborhood of the undeformed state, whereas at finite strain the sign of $f_S-\Delta_L$ depends on the constitutive relation, as discussed below.

Joule already recorded the inversion in 1859 as a sign change, with increasing load, of the adiabatic temperature change of stretched rubber~\cite{Joule1859}, which Thomson's formula quoted in the Introduction identifies with the sign change of the force--temperature coefficient later established at fixed length~\cite{Meyer1935,Anthony1942}.
The negative coefficient is thus a genuine response under the imposed constraints.
The apparent energetic contribution $f-T(\partial f/\partial T)_{P,L}=f_E+\Delta_L$ is the enthalpic derivative $(\partial H/\partial L)_{T,P}$, with $H=A+TS+PV$, rather than the intrinsic contribution $f_E$, and remains positive at zero force, where it equals $\Delta_L$.
The inversion has traditionally been attributed to the increase in the natural length caused by thermal expansion, and is removed in the classical analyses by redefining the stretch ratio from $\lambda$ to $\alpha$~\cite{Anthony1942,James1943,Oplatka1966}.

The sign of the isobaric coefficient follows from an identity that holds at every deformation.
Regarding $f$ as a function of $(T,P,L)$, the condition $df=0$ at fixed $P$ gives
\begin{equation}
\left(\frac{\partial f}{\partial T}\right)_{P,L}
=-k_P\left(\frac{\partial L}{\partial T}\right)_{P,f}.
\label{Eq:inv_identity}
\end{equation}
For $k_P>0$, the force at fixed length decreases on heating if and only if the specimen under constant load lengthens on heating, and an inversion point is a state at which the linear thermal expansion at constant load vanishes.
The sign change of the temperature coefficient of the length under tension verified by Joule~\cite{Joule1859} thus marks the same inversion point as that of his adiabatic temperature change.
At zero force, $(\partial L/\partial T)_{P,f}$ is the thermal expansion of the length of the unloaded specimen, $\bar L(T,P)$ [Eq.~(\ref{Eq:def_Lbar})], and Eq.~(\ref{Eq:inv_identity}) becomes
\begin{equation}
\left.\left(\frac{\partial f}{\partial T}\right)_{P,L}\right|_{f=0}
=-k_P\left(\frac{\partial\bar L}{\partial T}\right)_P,
\label{Eq:zero_force_slope}
\end{equation}
which requires neither the isotropy of the zero-force expansion nor incompressibility: for $k_P>0$, a positive longitudinal thermal expansion of the unloaded specimen implies a negative isobaric coefficient at zero force and, by continuity, at small extensions, i.e., thermoelastic inversion.

Under the isotropy of the zero-force expansion, Eq.~(\ref{Eq:zero_force_slope}) determines $\Delta_L$ in the undeformed state.
Because the specimen length equals the natural length at $\alpha=1$, the force vanishes identically there: $f(T,V,\alpha{=}1)=0$ for all $(T,V)$.
Hence, both $f_S$ and $T(\partial f/\partial T)_{P,\alpha}$ vanish at $\alpha=1$ [the former because fixing $(V,\alpha)$ is equivalent to fixing $(V,L)$; Sec.~\ref{Sect.2}], so that $\Delta_\alpha=0$ there.
Since $(\partial\bar L/\partial T)_P=\beta_\alpha\bar L/3$ by Eqs.~(\ref{Eq:L0_isotropic}) and (\ref{Eq:def_beta_alpha}), Eq.~(\ref{Eq:zero_force_slope}) then gives
\begin{equation}
\Delta_L\big|_{\alpha=1}
=-T\left(\frac{\partial f}{\partial T}\right)_{P,L}\bigg|_{\alpha=1}
=\left.\frac{\beta_\alpha TLk_P}{3}\right|_{\alpha=1}
>0,
\label{Eq:inv_limit}
\end{equation}
in agreement with Eq.~(\ref{Eq:Delta_diff}).
Inequality~(\ref{Eq:All_ineq}) is thus exact in the undeformed state for $\beta_\alpha>0$ and $k_P>0$, the latter being strict away from critical states, and the apparent entropic elasticity $T(\partial f/\partial T)_{P,L}=-\Delta_L$ is strictly negative there.
Equation~(\ref{Eq:zero_force_slope}) also yields the thermal expansion of the unloaded specimen without independent dilatometry: at zero force, the ratio of $(\partial f/\partial T)_{P,L}$ to $k_P$ equals $-(\partial\bar L/\partial T)_P$, i.e., $-\beta_\alpha\bar L/3$ under the isotropy of the zero-force expansion.
In practice, both derivatives are obtained by extrapolating the tensile data to zero force.

Physically, heating at fixed $P$ and $L$ expands the natural length, which reduces the effective stretch $\alpha$ and thereby the restoring force.
The isobaric coefficient can change sign only at an inversion point, at which $f_S=\Delta_L$.
For $\beta_\alpha>0$ and $f>0$, Eq.~(\ref{Eq:Delta_gamma}) casts this condition into
\begin{equation}
\left(\frac{\partial\ln f}{\partial\ln\lambda}\right)_{T,P}
=3\zeta+\frac{3}{\beta_\alpha T}\,\frac{f_S}{f},
\label{Eq:inv_general}
\end{equation}
without reference to a constitutive model.
Because the left-hand side, $Lk_P/f$, diverges as $f\to 0$, the isobaric coefficient is negative near the undeformed state.
This inversion region ends at the first solution of Eq.~(\ref{Eq:inv_general}), whose location is set by $\beta_\alpha T$, $\zeta$, and the entropic fraction $f_S/f$.
If there is none, the region extends to all extensions.
For the neo-Hookean model with $Q=Q(T)$, Eq.~(\ref{Eq:inv_general}) reduces to
\begin{equation}
\alpha_{\mathrm{inv}}^{3}=1+\beta_\alpha T\,\frac{f}{f_S}
=1+\beta_\alpha\,\frac{C_{10}}{C_{10}'}
\qquad (C_{10}'>0),
\label{Eq:alpha_inv_NH}
\end{equation}
where $C_{10}'=\mathrm{d}C_{10}/\mathrm{d}T$.
For the purely entropic case $C_{10}\propto T$, this gives $\alpha_{\mathrm{inv}}=(1+\beta_\alpha T)^{1/3}\simeq1+\beta_\alpha T/3$ (Appendix~\ref{App.E}), reproducing the classical result that the inversion strain is set by the thermal expansion coefficient~\cite{James1943,Chadwick1974}, whereas for a temperature-independent $C_{10}$ the coefficient remains negative at all extensions.

At finite strain, Eq.~(\ref{Eq:DeltaLV}) shows that inequality~(\ref{Eq:All_ineq}) holds if and only if $\beta_L(\partial f/\partial V)_{T,L}<0$, and neither mechanical stability nor incompressibility fixes the sign of $(\partial f/\partial V)_{T,L}$.
Whether inequality~(\ref{Eq:All_ineq}) persists thus depends on the constitutive relation, through the volume exponent: for $\beta_\alpha>0$ and $f>0$, it holds if and only if $\zeta<\tfrac13(\partial\ln f/\partial\ln\lambda)_{T,P}$ (Sec.~\ref{Sect.3}).
For the neo-Hookean model, $\Delta_L^{\mathrm{NH}}>0$ at every finite strain, in both extension and compression [Eq.~(\ref{Eq:DeltaL_NH})], whereas $\Delta_L$ changes sign at a finite stretch in the Mooney--Rivlin, Yeoh, and Gent examples of Sec.~\ref{sec:4C}.
A zero of $\Delta_L$ is distinct from an inversion point of the isobaric coefficient, which instead satisfies $f_S=\Delta_L$: the former is a zero of the strain-induced dilation $(\partial V/\partial L)_{T,P}$ (Sec.~\ref{Sect.3}), the latter a zero of the thermal expansion at constant load $(\partial L/\partial T)_{P,f}$ [Eq.~(\ref{Eq:inv_identity})].

It is instructive to contrast this behavior with the classical Mayer's relation, for which thermodynamic stability ($\kappa>0$) guarantees $C_V\leq C_P$~\cite{Landau1980}: the difference $C_P-C_V=TV\beta^2/\kappa$ [Eq.~(\ref{Eq:Mayer1})] is proportional to the square of a single cross response.
In the thermoelastic case, $\Delta_L$ is proportional to the product of two distinct cross responses [Eq.~(\ref{Eq:DeltaLV})], so stability leaves its sign free.
The closure relation [Eq.~(\ref{Eq:closure})] constrains only its magnitude, through the two nonnegative response differences.
Near the undeformed state, the sign is fixed by Eq.~(\ref{Eq:inv_limit}) and is positive for $\beta_\alpha>0$ (reversed for $\beta_\alpha<0$), whereas at finite strain it remains a constitutive property.

\begin{figure*}[htb]
\begin{center}
\includegraphics[width=0.95\linewidth]{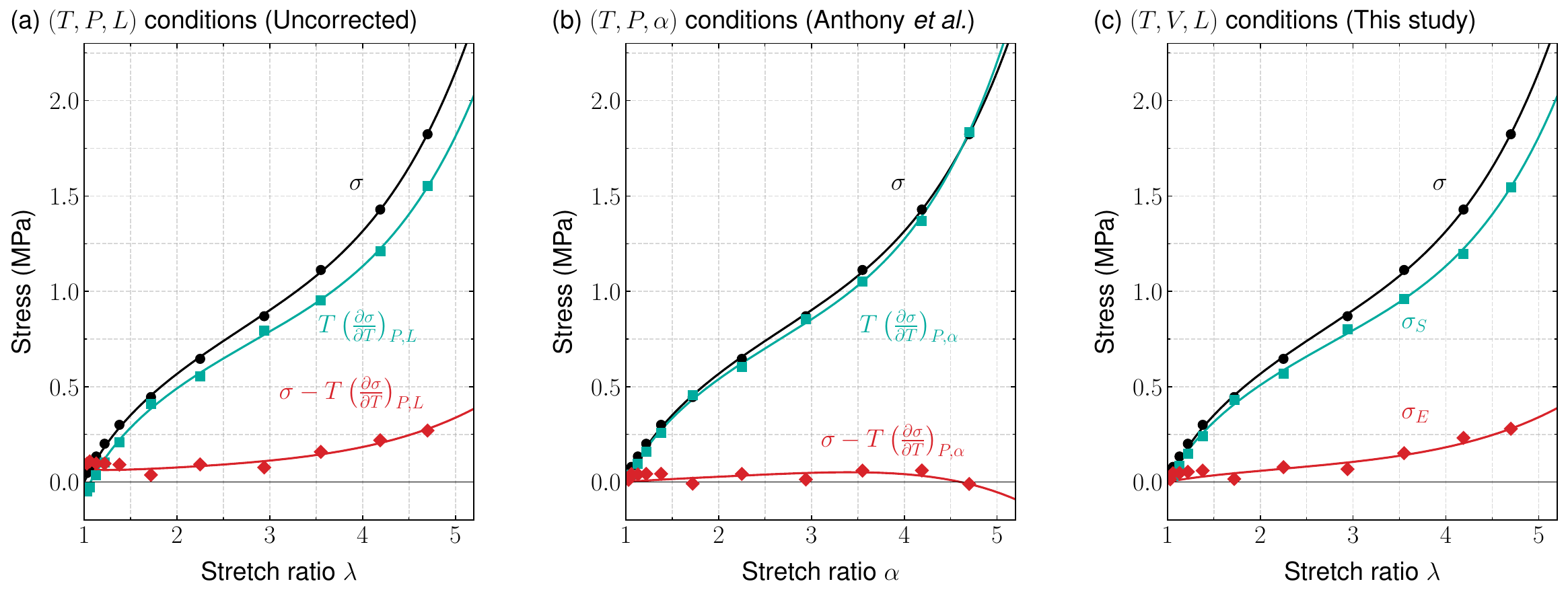}
\caption{
Reanalysis of the data of Anthony \textit{et~al.}~\cite{Anthony1942} under three sets of conditions; all quantities are evaluated at $T=T_{\mathrm{ref}}=293~\mathrm{K}$, and $\sigma$ denotes the engineering stress.
The original experiment was performed under constant pressure at fixed sample length, i.e., under $(T,P,L)$ conditions.
Symbols are values at the measured stretch ratios; curves are obtained from the Yeoh-model representation of $\sigma(T,P,L)$ (Table~\ref{table:Yeoh_parameters}).
(a) $(T,P,L)$ conditions, obtained directly from the fixed-length data: apparent entropic [$T(\partial\sigma/\partial T)_{P,L}$] and energetic [$\sigma - T(\partial\sigma/\partial T)_{P,L}$] contributions. 
The thermoelastic inversion appears at small strains.
(b) $(T,P,\alpha)$ conditions, obtained following Anthony \textit{et~al.}~\cite{Anthony1942}, by correcting for the thermal-expansion-induced change in the natural length.
The thermoelastic inversion is eliminated.
(c) $(T,V,L)$ conditions: intrinsic entropic ($\sigma_S$) and energetic ($\sigma_E$) contributions, obtained as described in the main text.
The inversion is absent, and the energetic contribution at large deformations differs from~(b).
}
\label{Fig:Yeoh}
\end{center}
\end{figure*}

\section{Reanalysis of the thermoelastic data of Anthony et al.}
\label{Sect.6}

In this section, we demonstrate our framework by reanalyzing the classical data of Anthony \textit{et~al.}~\cite{Anthony1942}, in which the engineering stress $\sigma\equiv f/A_0$ of natural rubber was measured as a function of temperature at fixed length, i.e., under $(T,P,L)$ conditions.
Here, $A_0=V_0/L_0$ is the cross-sectional area of the undeformed specimen in the reference state, which we take at $T_0=T_{\mathrm{ref}}=293~\mathrm{K}$.
We analyze the same data set in three ways: directly under $(T,P,L)$ conditions, under $(T,P,\alpha)$ conditions following Anthony \textit{et~al.}, and under $(T,V,L)$ conditions using the thermoelastic corrections.
With $\sigma_S\equiv f_S/A_0$ and $\sigma_E\equiv f_E/A_0=\sigma-\sigma_S$ denoting the intrinsic entropic and energetic contributions to the stress, Eqs.~(\ref{Eq:def_DeltaL}) and (\ref{Eq:def_Deltaalpha}) give
\begin{equation}
\sigma_S=T\left(\frac{\partial\sigma}{\partial T}\right)_{P,L}+\frac{\Delta_L}{A_0}
=T\left(\frac{\partial\sigma}{\partial T}\right)_{P,\alpha}+\frac{\Delta_\alpha}{A_0},
\label{Eq:sigmaS}
\end{equation}
where the two routes are equivalent by Eq.~(\ref{Eq:Delta_diff}).
For the curves, the corrections $\Delta_L$ and $\Delta_\alpha$ are evaluated from the Yeoh-model expressions, Eqs.~(\ref{Eq:DeltaL_Y}) and (\ref{Eq:Deltaalpha_Y}) with $N=3$; the symbols are evaluated series by series from Eq.~(\ref{Eq:working_L}).
Both procedures are described below and use the incompressible limit of Sec.~\ref{Sect.3}, i.e., $\beta_L\simeq\beta_\alpha$ and $Q=Q(T)$.
The isochoric contributions so obtained are estimates conditional on the constitutive volume dependence specified in Sec.~\ref{Sect.4}, i.e., on the value of $\zeta$ given by Eq.~(\ref{Eq:gamma_I1}).

The reported stress values, expressed in gram-force per square centimeter, were converted to MPa, and the engineering strain $\varepsilon$ was converted to the stretch ratio $\lambda=1+\varepsilon$.
The data ($47$ points read from Figs.~1 and 2 of Ref.~\cite{Anthony1942}) comprise eleven series, each measured on a specimen held at a fixed length ($1.03\leq\lambda\leq4.70$) while the temperature was varied.
Because the points within a series share the same length setting and are therefore not statistically independent, we treat each series as a unit.
At each fixed $\lambda$, the stress was fitted as a linear function of temperature, and the regression was used to evaluate the stress at $T=283,293,\ldots,343~\mathrm{K}$.
These reconstructed isotherms are derived from the same regressions and are not independent measurements.
The circles in Fig.~\ref{Fig:Yeoh} represent the stress at $T_{\mathrm{ref}}$ obtained from these linear regressions.
The squares and diamonds in Fig.~\ref{Fig:Yeoh}(a) are the corresponding apparent entropic and energetic contributions at $T_{\mathrm{ref}}$, $T(\partial\sigma/\partial T)_{P,L}$ and $\sigma-T(\partial\sigma/\partial T)_{P,L}$, calculated from the regression slopes.
The thermal expansion enters through $Q(T)=\exp[\beta_\alpha(T-T_{\mathrm{ref}})]$ with the representative value $\beta_\alpha=6.6\times10^{-4}~\mathrm{K^{-1}}$ for natural rubber~\cite{Scott1935}, taken as independent of temperature.

To determine an appropriate strain energy density function, the reconstructed stress--stretch data at each temperature were fitted, with $I_1=\lambda^2+2Q/\lambda$, using the neo-Hookean [Eq.~(\ref{Eq:NH})], Gent [Eq.~(\ref{Eq:WG})], and Yeoh [Eq.~(\ref{Eq:WY}) with $N=3$] models, all of which belong to the class $W(T,I_1)$, for which $\zeta$ follows from the isothermal stress--stretch curve (Sec.~\ref{sec:4C}).
As detailed in Appendix~\ref{App.C}, comparison of the root-mean-square error showed that the Yeoh model provided the best description of the stress.
This choice is consistent with previous studies demonstrating the effectiveness of the Yeoh model for nonlinear uniaxial deformation~\cite{Shahzad2015,He2022,Ricker2023}, and the Yeoh model is adopted in the following.
The black curves in Fig.~\ref{Fig:Yeoh} show the Yeoh-model fits at $T=T_{\mathrm{ref}}$.
At each of the seven temperatures, the three coefficients $C_{i0}$ were fitted to the reconstructed isotherm, and each was then represented by a linear function of $T$ over 283--343~K.
The resulting regression parameters are summarized in Table~\ref{table:Yeoh_parameters}, and the results at large stretch are insensitive to the choice of the temperatures at which the isotherms are evaluated.
This representation provides an analytical form of $\sigma(T,P,L)$ near $T_{\mathrm{ref}}$, from which the apparent contributions $T(\partial\sigma/\partial T)_{P,L}$ and $\sigma-T(\partial\sigma/\partial T)_{P,L}$ follow directly, and $\sigma_S$ and $\sigma_E$ through Eq.~(\ref{Eq:sigmaS}) (green and red curves in Fig.~\ref{Fig:Yeoh}).
The symbols in Fig.~\ref{Fig:Yeoh}(c) were obtained from Eq.~(\ref{Eq:working_L}) with the measured stress and slope of each series, the local stiffness of the measured isotherm at $T_{\mathrm{ref}}$ (from a shape-preserving interpolation of the reduced stress $\sigma/(\lambda-\lambda^{-2})$), and $\zeta$ of the Yeoh representation, so that the constitutive model enters only through $\zeta$.
The Yeoh representation reproduces the stress to within $2\%$ for $\lambda\geq1.72$ but underestimates it at small stretch ratios: by $5\%$--$13\%$ for $1.13\leq\lambda\leq1.38$, and by $28\%$ and $38\%$ at $\lambda=1.06$ and $1.03$.
There, the reduced stress increases toward small stretch as in a Mooney plot, which the Yeoh representation, whose reduced stress is stationary at $\lambda=1$, does not capture.
At the two smallest stretch ratios, an uncertainty of about $1\%$ in the unstrained length, measured after the experiment~\cite{Anthony1942}, has a comparable effect.
The curves beyond the largest measured stretch, $\lambda=4.70$, are extrapolations.

\begin{table}[t]
    \caption{
        Reference values and temperature derivatives of the Yeoh coefficients
        at $T_{\mathrm{ref}}=293~\mathrm{K}$.
    }
    \label{table:Yeoh_parameters}
    \begin{ruledtabular}
        \begin{tabular}{crr}
            Parameter
            & $C_{i0}^{\mathrm{ref}}$ (MPa)
            & $\mathrm{d}C_{i0}/\mathrm{d}T$ (MPa K$^{-1}$)
            \\
            \hline
            $C_{10}$ & $1.68\times10^{-1}$              & $5.17\times10^{-4}$  \\
            $C_{20}$ & $-1.75\times10^{-3}$  & $-5.98\times10^{-6}$ \\
            $C_{30}$ & $8.42\times10^{-5}$   & $2.48\times10^{-7}$
        \end{tabular}
    \end{ruledtabular}
\end{table}

\begin{figure}[t!]
\begin{center}
\includegraphics[width=0.9\linewidth]
{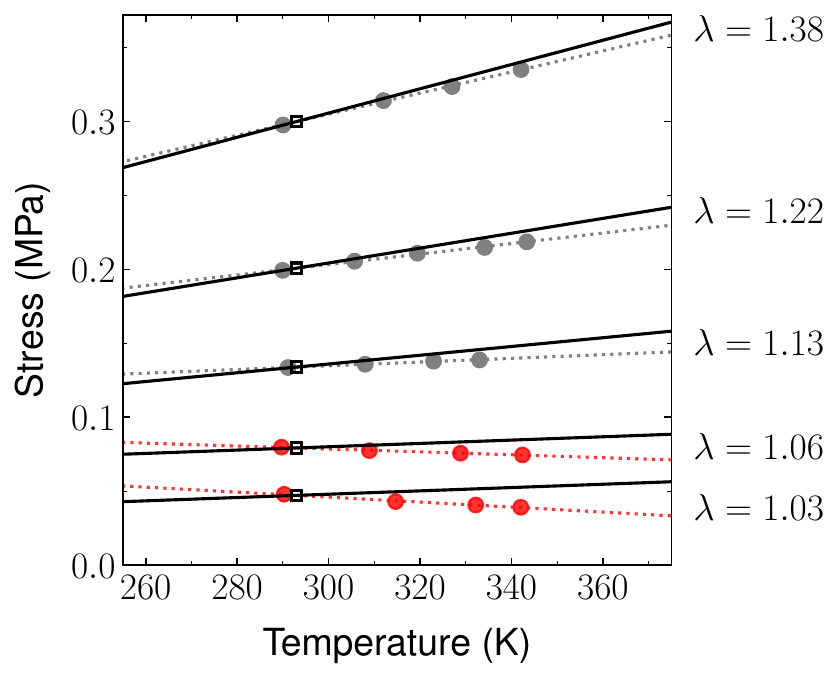}
\caption{
Elimination of the thermoelastic inversion by converting the isobaric slopes $(\partial\sigma/\partial T)_{P,L}$ to the isochoric slopes $(\partial\sigma/\partial T)_{V,L}$, where $\sigma$ is the engineering stress.
Dotted lines are linear fits to the fixed-length data of
Anthony \textit{et~al.}~\cite{Anthony1942} (filled circles);
red dotted lines indicate the two smallest stretch ratios ($\lambda=1.03$ and $1.06$), where the isobaric slope is negative (thermoelastic inversion).
Open squares are the stress at $T_{\mathrm{ref}}=293~\mathrm{K}$ obtained from the linear fits.
Solid lines are the local isochoric tangents through the open squares, with slopes obtained by adding $\Delta_L/(A_0T)$ [Eq.~(\ref{Eq:sigmaS})] to the slopes of the dotted lines, with $\Delta_L$ evaluated as for the symbols in Fig.~\ref{Fig:Yeoh}(c).
They are positive for all stretch ratios shown.
}\label{Fig:ThermoInv}
\end{center}
\end{figure}

Figure~\ref{Fig:ThermoInv} shows the linear fits at the smallest stretch ratios.
For the two smallest values ($\lambda=1.03$ and $1.06$; red), the isobaric coefficient $(\partial\sigma/\partial T)_{P,L}$ is negative, $(-1.69\pm0.12)\times10^{-4}$ and $(-0.99\pm0.06)\times10^{-4}~\mathrm{MPa\,K^{-1}}$ (standard errors of the linear regressions): this is the thermoelastic inversion~\cite{Joule1859,Meyer1935}, in which the apparent entropic contribution becomes negative while the apparent energetic contribution remains finite.
The solid lines are the local isochoric tangents at $T_{\mathrm{ref}}$, whose slopes $(\partial\sigma/\partial T)_{V,L}=(\partial\sigma/\partial T)_{P,L}+\Delta_L/(A_0T)$ follow from Eq.~(\ref{Eq:sigmaS}), with $\Delta_L$ evaluated as for the symbols in Fig.~\ref{Fig:Yeoh}(c).
They are positive for all stretch ratios displayed.
This is a result of the present analysis for these data, whereas Sec.~\ref{Sect.5} guarantees only the vanishing of $\sigma_S$ at $\alpha=1$ and the thermoelastic inversion in its neighborhood.
For the Yeoh representation, Eq.~(\ref{Eq:inv_general}) locates the inversion point at $\lambda\simeq1.07$, consistent with the sign change of the measured slopes between $\lambda=1.06$ and $1.13$ (Fig.~\ref{Fig:ThermoInv}).

Figure~\ref{Fig:Yeoh} compares the three analyses over the full range of deformation.
Because $Q(T_{\mathrm{ref}})=1$, the stretch ratios $\lambda$ and $\alpha$ coincide at $T_{\mathrm{ref}}$, and the three panels describe the same mechanical states.
Under $(T,P,L)$ conditions [Fig.~\ref{Fig:Yeoh}(a)], the apparent entropic contribution is negative near the zero-force state, and the apparent energetic contribution remains finite as $\lambda\to 1$: 
extrapolated to zero force, the measured slopes give $-T(\partial\sigma/\partial T)_{P,L}\simeq0.07$--$0.08~\mathrm{MPa}$, in agreement with Eq.~(\ref{Eq:inv_limit}), which gives $0.069~\mathrm{MPa}$ for the stiffness measured between the two smallest stretch ratios, $1.07~\mathrm{MPa}$, and $\Delta_L/A_0=2\beta_\alpha TC_{10}\simeq0.065~\mathrm{MPa}$ for the Yeoh representation.
Conversely, Eq.~(\ref{Eq:zero_force_slope}) applied to these data gives $\beta_\alpha=(5$--$8)\times10^{-4}~\mathrm{K^{-1}}$, depending on the extrapolation, which brackets the dilatometric value, $6.6\times10^{-4}~\mathrm{K^{-1}}$~\cite{Scott1935}.
Figure~\ref{Fig:Yeoh}(b) shows the analysis following Anthony \textit{et~al.}~\cite{Anthony1942}: the stretch ratio is redefined as $\alpha=\lambda Q(T)^{-1/3}$, so that $\sigma(T,P,\alpha)$ is the same fitted function expressed in $\alpha$.
The temperature derivative at fixed $\alpha$ follows by the chain rule, $(\partial\sigma/\partial T)_{P,\alpha}=(\partial\sigma/\partial T)_{P,L}+(\beta_\alpha\lambda/3)(\partial\sigma/\partial\lambda)_{T,P}$, and the symbols in Fig.~\ref{Fig:Yeoh}(b) apply this relation to the measured fixed-length slopes with the local stiffness of the measured isotherm.
The inversion at small strains is eliminated.
However, these fixed-$\alpha$ derivatives are not the intrinsic contributions, since $T(\partial\sigma/\partial T)_{P,\alpha}=\sigma_S-\Delta_\alpha/A_0$ [Eq.~(\ref{Eq:def_Deltaalpha})].
Under $(T,V,L)$ conditions [Fig.~\ref{Fig:Yeoh}(c)], which correspond to the definition of the entropic elasticity in Eq.~(\ref{Eq:VFix}), the inversion is likewise absent, and the fitted $\sigma_E$ is positive and increases with deformation over the measured range while $\sigma_S$ remains dominant.
By contrast, the fixed-$\alpha$ quantity $\sigma-T(\partial\sigma/\partial T)_{P,\alpha}$ in Fig.~\ref{Fig:Yeoh}(b) passes through a maximum near $\alpha\approx3.4$ and then decreases.
Within the Yeoh representation, this decrease is not an artifact of the data but reflects the residual correction $\Delta_\alpha=-\beta_\alpha T\zeta f$ [Eq.~(\ref{Eq:Delta_gamma})], which separates the fixed-$\alpha$ derivative from the isochoric one: its magnitude relative to the force, $\beta_\alpha T\zeta$, increases at large deformations as $\zeta$ increases.
Strain-induced crystallization, which may occur at the larger extensions and is known to complicate thermoelastic measurements~\cite{Allen1971}, is not resolved by these data and could alter the volume dependence assumed in Sec.~\ref{Sect.4}.
The fixed-length correction itself changes sign within the measured range: for the parameters of Table~\ref{table:Yeoh_parameters}, $\Delta_L^{\mathrm{Y}}$ vanishes at $\lambda\simeq4.35$ (Sec.~\ref{sec:4C}), near which the isobaric and isochoric fixed-length coefficients differ only slightly.

\begin{figure}[tb]
\begin{center}
\includegraphics[width=0.9\linewidth]
{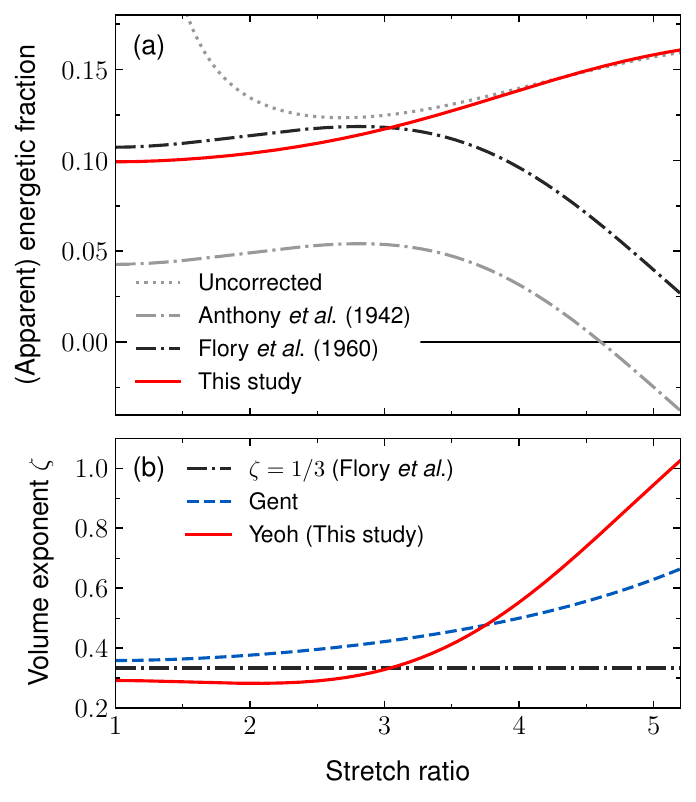}
\caption{
(a) Energetic fraction of the stress, extracted from the same data set of Anthony \textit{et~al.}~\cite{Anthony1942} under different conditions; the curves are obtained from the Yeoh representation (Table~\ref{table:Yeoh_parameters}).
Under $(T,P,L)$ conditions (``Uncorrected''), the apparent energetic contribution remains nonzero at zero force, so the apparent fraction $\left[\sigma-T(\partial\sigma/\partial T)_{P,L}\right]/\sigma$ diverges as $\lambda\to 1$.
Anthony \textit{et~al.}~\cite{Anthony1942} eliminated the thermoelastic inversion by transforming to $(T,P,\alpha)$ conditions.
The correction of Flory \textit{et~al.}~\cite{Flory-Ciferri-Hoeve1960,Flory1961,Ciferri1961} adds $\beta_\alpha T/3$ to the fixed-$\alpha$ fraction, which corresponds to $\zeta=1/3$ in Eq.~(\ref{Eq:working_alpha}).
The present analysis uses the Yeoh correction [Eq.~(\ref{Eq:sigmaS})] within the constitutive assumptions of Sec.~\ref{Sect.4}.
At large deformations, it yields a larger fraction than the other two analyses.
(b) Volume exponent $\zeta$ [Eq.~(\ref{Eq:gamma_I1})] of the Yeoh (solid; Table~\ref{table:Yeoh_parameters}) and Gent (dashed; Appendix~\ref{App.C}) representations of the same data at $Q=1$; the dash-dotted line is the value $1/3$ assumed in the correction of Flory \textit{et~al.}
The volume correction to the energetic fraction is $\beta_\alpha T\zeta$ [Eq.~(\ref{Eq:working_alpha})].
In both panels, the curves beyond the largest measured stretch ratio, $\lambda=4.70$, are extrapolations.
}\label{Fig:SeS}
\end{center}
\end{figure}

Figure~\ref{Fig:SeS}(a) shows the energetic fraction $\sigma_E/\sigma$ and its apparent counterparts as functions of the stretch ratio.
Although the same data are analyzed, the apparent fraction depends on the constraint under which the temperature derivative is taken, whereas the intrinsic fraction $\sigma_E/\sigma$ is unique.
Under the original $(T,P,L)$ conditions, the apparent energetic contribution remains finite as $\sigma\to 0$, causing $[\sigma-T(\partial\sigma/\partial T)_{P,L}]/\sigma$ to diverge in the undeformed limit ($\lambda\to 1$).
The analysis of Anthony \textit{et~al.}~\cite{Anthony1942} [$(T,P,\alpha)$ conditions] removes this divergence but yields a decrease of $[\sigma-T(\partial\sigma/\partial T)_{P,\alpha}]/\sigma$ in the large-deformation regime, with a sign change at $\alpha\approx4.6$.

Flory and co-workers~\cite{Flory-Ciferri-Hoeve1960,Flory1961,Ciferri1961} proposed that $\sigma_E/\sigma$ under $(T,V,\alpha)$ conditions can be obtained by adding $\beta_\alpha T/3$ to the fraction determined under $(T,P,\alpha)$ conditions.
By Eq.~(\ref{Eq:working_alpha}), the exact addition is $\beta_\alpha T\zeta$.
The correction of Flory \textit{et~al.}\ thus corresponds to $\zeta=1/3$, i.e., to a force that scales as $Q^{1/3}$ at fixed $\alpha$, irrespective of its dependence on $\alpha$.
Within the class $W(T,I_1)$ adopted here, $\zeta=1/3$ only where $W_{11}\equiv\partial^2W/\partial I_1^2$ vanishes [Eq.~(\ref{Eq:gamma_I1})], i.e., everywhere only for the neo-Hookean model.
For the Yeoh model, $W_{11}=2C_{20}+6C_{30}J_1$ changes sign at $J_1=-C_{20}/(3C_{30})$, i.e., at $\lambda\simeq3.0$ for the parameters of Table~\ref{table:Yeoh_parameters}.
There, $\zeta=1/3$ [Fig.~\ref{Fig:SeS}(b)], and the curves of the two corrections in Fig.~\ref{Fig:SeS}(a) cross.

At small strains, these two corrections differ only slightly: for the Yeoh model at $Q=1$, $\zeta\to1/3+4C_{20}/C_{10}\simeq0.29$ as $\lambda\to1$, which places our curve below that of Flory \textit{et~al.}\ by $4\beta_\alpha T|C_{20}|/C_{10}\simeq0.008$.

At large deformations, the higher-order terms of the Yeoh model increase $W_{11}$ and hence $\zeta$, which reaches $0.82$ at $\lambda=4.70$ [Fig.~\ref{Fig:SeS}(b)], and the three estimates of the energetic fraction separate: at $\lambda=4.70$, the fixed-$\alpha$ analysis gives $\sigma_E/\sigma=-0.01$, the correction of Flory \textit{et~al.}\ gives $\sigma_E/\sigma=0.06$, and the present analysis gives $\sigma_E/\sigma=0.15$.
These differences are determined by $\zeta$, i.e., by the coefficients $C_{i0}$ alone, and do not involve their temperature derivatives.
The conclusion that the present analysis yields a larger energetic fraction than the two earlier analyses at large deformations is therefore insensitive to the uncertainty of the temperature slopes.
It rests, however, on the value of $\zeta$ implied by the constitutive assumption of Sec.~\ref{Sect.4}, which can be tested independently through Eq.~(\ref{Eq:dilation_gamma}).
In the upturn of the stress, this assumption is not purely conventional: if the chain stretch of the eight-chain model~\cite{Arruda1993} follows the total deformation, $\lambda_{\mathrm{chain}}^{2}=I_1/3$, the model is of the form $W(T,I_1)$ and gives $\zeta>1/3$ there.
Since $\beta_\alpha T\simeq0.19$, a change $\delta\zeta$ in the volume exponent shifts the fraction by $0.19\,\delta\zeta$.
For instance, with the value $\zeta\simeq0.58$ of the Gent representation of the same data at $\lambda=4.70$ [Fig.~\ref{Fig:SeS}(b)], the fraction becomes, with the fixed-$\alpha$ estimate unchanged, $\sigma_E/\sigma\simeq0.11$, which still exceeds the value $0.06$ given by the correction of Flory \textit{et~al.}, because $\zeta>1/3$ wherever $W$ is convex in $I_1$ (Sec.~\ref{sec:4C}).

The fraction itself is less precisely determined than these differences.
For the curve of the Yeoh representation, standard errors estimated by a delete-one jackknife over the eleven series give 
$\sigma_E/\sigma=0.10\pm0.05$ at $\lambda=1.03$, 
$0.12\pm0.02$ at $\lambda=3$, 
$0.14\pm0.01$ at $\lambda=4$, 
and $0.15\pm0.04$ at $\lambda=4.70$.
The curve increases with deformation, but the increase between the smallest and largest stretch ratios, $0.05\pm0.05$, is not resolved by these data.
For the six series with $\lambda\geq1.72$, the values obtained from Eq.~(\ref{Eq:working_L}) lie between $0.04$ and $0.16$, with a mean of $0.11$ and a standard deviation of $0.05$, consistent with the curve.
The fraction is thus positive and of order $0.1$ for $\lambda\gtrsim1.7$.
This value is comparable to that measured directly at constant volume for natural rubber, $0.12\pm0.02$, independent of the extension for $1.1<\lambda<2.1$~\cite{Allen1971}.
With $\zeta$ close to zero, as the dilation data indicate at these extensions (Appendix~\ref{App.Z}), instead of the value $\simeq0.3$ of the Yeoh representation, the present estimate would be lower by about $0.06$.
At smaller stretch ratios, the jackknife error of the curve does not represent the uncertainty of the fraction, which is not determined by these data.
The stiffness term of Eq.~(\ref{Eq:working_L}) contributes $-(\beta_\alpha T/3)(\partial\ln\sigma/\partial\ln\lambda)_{T,P}$ to the fraction, whose magnitude diverges as $\lambda\to1$, so that a relative error $\epsilon$ in the local stiffness shifts the fraction by $-1.8\epsilon$ at $\lambda=1.03$, $-0.4\epsilon$ at $\lambda=1.13$, and $-0.1\epsilon$ at $\lambda=1.72$.
The values obtained from Eq.~(\ref{Eq:working_L}) for the five series with $\lambda\leq1.38$ lie between $0.2$ and $0.6$.
They are subject to the uncertainties of $\beta_\alpha$, of the local stiffness, of the unstrained length, and of $\zeta$, which we cannot bound independently, and the constant-volume measurements on natural rubber show no larger fraction at $\lambda>1.1$~\cite{Allen1971}; we therefore do not interpret them as a larger fraction at small stretch.
Fixed-length data constrain the energetic fraction only where the stretch is not small.

A strain dependence of the fraction would not be a consequence of the nonlinearity of $W$ by itself.
At fixed $(V,L)$, the invariants are independent of $T$ [Eq.~(\ref{Eq:fS_X})], and the Yeoh model gives
\begin{equation}
\frac{\sigma_E}{\sigma}
=1-T\,\frac{C_{10}'+2C_{20}'J_1+3C_{30}'J_1^{2}}{C_{10}+2C_{20}J_1+3C_{30}J_1^{2}},
\label{Eq:Yeoh_fraction}
\end{equation}
where primes denote temperature derivatives.
If the three coefficients had the same ratio $C_{i0}'/C_{i0}$, $\sigma_E/\sigma$ would be independent of strain however nonlinear the stress--strain relation.
More generally, at fixed $V$ and for $\sigma\neq0$, the fraction is independent of strain throughout a temperature interval if and only if the stress factorizes there as $\sigma=a(T,V)\,b(V,L)$, i.e., if the shape of the isothermal stress--stretch curve is independent of temperature over that interval.
A strain-dependent fraction therefore signals a temperature-dependent shape of this curve, not its nonlinearity.
Within the Yeoh representation, the increase of the fitted curve in Fig.~\ref{Fig:SeS}(a), which the data do not resolve, originates in the different temperature dependences of $C_{10}$, $C_{20}$, and $C_{30}$ (Table~\ref{table:Yeoh_parameters}), weighted by their strain-dependent contributions to the stress.
Since $C_{20}<0$, these weights are not all positive, and the fraction at large strain is not bounded by the fractions of the individual terms.
The macroscopic reanalysis does not by itself identify the molecular origin of this temperature dependence.

This observation bears on models of finite chain extensibility.
In statistical models such as the inverse-Langevin chain~\cite{Kuhn1942} and the eight-chain model of Arruda and Boyce~\cite{Arruda1993}, the stress at fixed volume is proportional to $T$ when the number $n$ of statistical segments per chain is independent of temperature.
The upturn of the stress at large strain is then purely entropic, and $\sigma_E=0$ at every strain.
The Gent model, although phenomenological, reproduces the upturn of these models~\cite{Horgan2002}, with $J_m$ playing the role of the limiting chain extensibility [the eight-chain model locks at $I_1=3n$, i.e., $J_m=3(n-1)$], and thus provides a simple representation of them.
Differentiating Eq.~(\ref{Eq:WG}) at fixed $(V,L)$ gives
\begin{equation}
\frac{\sigma_E}{\sigma}
=1-\frac{TG'}{G}+\frac{TJ_1J_m'}{J_m\left(J_m-J_1\right)},
\label{Eq:Gent_fraction}
\end{equation}
so that the fraction is independent of strain for a temperature-independent $J_m$, vanishing for $G\propto T$ in accordance with the statistical models, and increases with strain if and only if $J_m'>0$.
The simplest account of the energetic contribution gives no strain dependence.
For freely jointed chains of fixed contour length whose segment length $b(T)$ varies through the populations of rotational isomeric states~\cite{Flory1969}, the argument of the inverse Langevin function is fixed by the deformation, and the stress at fixed volume is proportional to $T/b$.
The fraction then retains its Gaussian value $T\,\mathrm{d}\ln\langle r^2\rangle_0/\mathrm{d}T$ at all strains, where $\langle r^2\rangle_0$ is the unperturbed mean-square end-to-end distance of the chains~\cite{Ciferri1961}.
The fraction of order $0.1$ obtained here up to $\lambda=4.70$ is compatible with this picture.
An increase with strain, which the present data suggest but do not resolve, would require a temperature-dependent shape of the isochoric stress--stretch curve ($J_m'>0$ in the Gent model) and hence physics beyond this picture.

\begin{figure}[t]
\begin{center}
\includegraphics[width=0.95\linewidth]{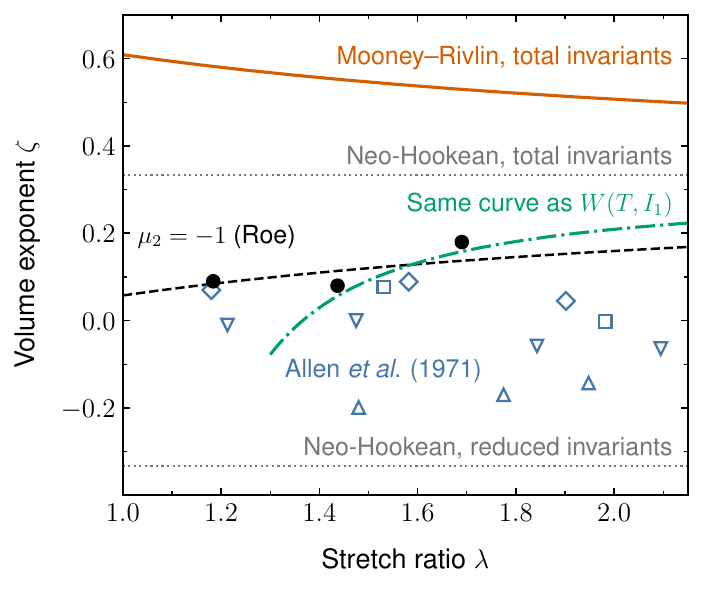}
\caption{
Volume exponent $\zeta$ of the force [Eq.~(\ref{Eq:def_gamma})] of natural rubber as a function of the stretch ratio at $Q=1$.
Symbols are values obtained from measurements: filled circles, from the strain-induced dilation of the specimen of Ref.~\cite{Allen1963} (Table~1 of Ref.~\cite{Roe1966}); open symbols, from the pressure coefficients of the force of samples A (upward triangles), B (squares), C (diamonds), and D (downward triangles) of Ref.~\cite{Allen1971}, through Eq.~(\ref{Eq:Delta_gamma}).
States with $\lambda<1.1$, where the determination is ill-conditioned, are omitted.
Curves are obtained from the Mooney--Rivlin fit of Ref.~\cite{Roe1966} to the stress--stretch curve of the specimen of Ref.~\cite{Allen1963} ($r\simeq0.7$) with different volume dependences: both terms in the total invariants (solid; Sec.~\ref{sec:4C}), volume dependence of the $I_2$ term inferred from the dilation data by Roe~\cite{Roe1966} (dashed), and the same stress--stretch curve represented by $W(T,I_1)$ (dash-dotted, shown for $\lambda\geq1.3$).
Dotted lines are the neo-Hookean values in the total ($1/3$) and reduced ($-1/3$) invariants.
}\label{Fig:zeta}
\end{center}
\end{figure}

\section{Conclusions}
\label{Sect.7}

We have formulated the isobaric-to-isochoric transformation of thermoelastic data within macroscopic thermodynamics, which is required to separate the entropic and energetic contributions to elasticity from measurements at constant pressure.
The correction at fixed length [Eq.~(\ref{Eq:def_DeltaL})] obeys a closure relation with the differences between the isobaric and isochoric heat capacities and tangent stiffnesses [Eq.~(\ref{Eq:closure})], which constitutes a thermoelastic counterpart of Mayer's relation: the three differences have a common origin, and the relation fixes the magnitude of the correction but, unlike that of $C_P-C_V$, not its sign.
The sign is fixed only near zero force, where the correction equals $T$ times the product of the thermal expansion of the unloaded specimen and the isobaric tangent stiffness [Eq.~(\ref{Eq:inv_limit})].
Thermoelastic inversion is a direct consequence of this result: it follows from thermal expansion alone and is compatible with purely entropic elasticity (Appendix~\ref{App.E}), and the inversion point is the state at which the linear thermal expansion at constant load vanishes [Eq.~(\ref{Eq:inv_identity})].

For the analysis of data, the transformation takes the form of the working formulas, Eqs.~(\ref{Eq:working_alpha}) and (\ref{Eq:working_L}), which recast the relations of Roe~\cite{Roe1966} through corrections that remain regular in the undeformed state.
Beyond quantities measured at constant pressure, they require a single dimensionless function, the volume exponent $\zeta$ of the force [Eq.~(\ref{Eq:def_gamma})], which is accessible through the strain-induced dilation [Eq.~(\ref{Eq:dilation_gamma})].
The classical correction for Gaussian networks corresponds to $\zeta=1/3$.
For a strain energy density function $W(T,I_1)$ written in the total invariants, $\zeta$ is determined by the isothermal stress--stretch curve and exceeds $1/3$ wherever the material stiffens relative to the neo-Hookean form.
Explicit corrections, exact at finite compressibility, have been given for the neo-Hookean, Mooney--Rivlin, Yeoh, and Gent models (Sec.~\ref{sec:4C}), and the correction at fixed length changes sign in the nonlinear ones.
For natural rubber at moderate extensions, the measured dilation gives values of $\zeta$ well below that implied by the $I_2$ term of the Mooney--Rivlin model in the total invariants (Appendix~\ref{App.Z}).

For the data of Anthony \textit{et~al.}~\cite{Anthony1942}, analyzed at $293~\mathrm{K}$ with the volume dependence of the Yeoh model, the transformation removes the inversion (Figs.~\ref{Fig:Yeoh} and \ref{Fig:ThermoInv}) and yields an energetic fraction that is positive and of order $0.1$ for $\lambda\gtrsim1.7$ [Fig.~\ref{Fig:SeS}(a)].
At the largest stretch ratio, $\lambda=4.70$, we obtain $\sigma_E/\sigma=0.15\pm0.04$, compared with $0.06$ for the correction of Flory \textit{et~al.}~\cite{Flory-Ciferri-Hoeve1960,Flory1961,Ciferri1961}.
The difference, $\beta_\alpha T(\zeta-1/3)$, is positive for any $W(T,I_1)$ in the total invariants that reproduces the stiffening of the stress--stretch curve.
The energetic fraction thus persists into the upturn of the stress.
Whether it also increases with strain, which within the Gent description of the upturn would require a temperature-dependent limiting extensibility, remains open.

The present formulation does not rely on Gaussian statistics or affine deformation and therefore applies to large deformations and to systems at fixed composition, such as solvent-rich gels, for which these assumptions are not established.
The identities for $\Delta_L$ in Sec.~\ref{Sect.2}, including the closure relation, and Eq.~(\ref{Eq:zero_force_slope}) hold for elastically anisotropic solids as well.
The working formulas additionally require an isotropic zero-force expansion.
What the formulation leaves open is $\zeta$ itself: measurements of the strain-induced dilation at large deformations, combined with the bulk modulus and the tangent stiffness, would determine $\zeta$ through Eq.~(\ref{Eq:dilation_gamma}) and thereby test the volume dependence assumed here as well as that predicted by microscopic models.

\begin{acknowledgments}
This study was supported by JST ERATO Grant Number JPMJER2401, JST FOREST Program Grant Number JPMJFR232A, JSPS KAKENHI Grant Numbers JP23K22458 and JP25K00966, and JST SPRING Grant Number JPMJSP2108.
\end{acknowledgments}

\begin{figure*}[tb]
\begin{center}
\includegraphics[width=0.95\linewidth]{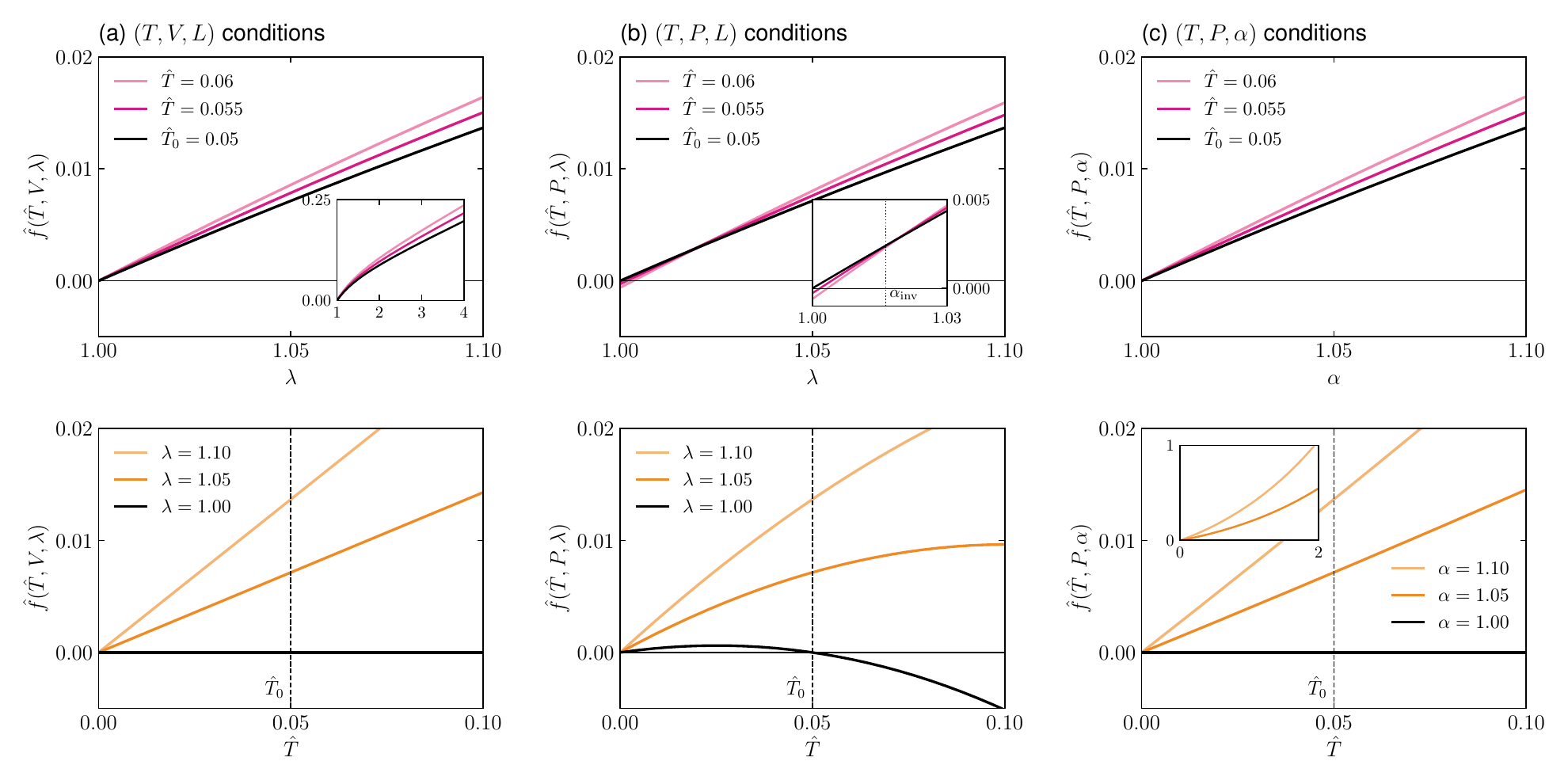}
\caption{
Thermoelastic inversion in a purely entropic neo-Hookean solid ($C_{10}=c\hat{T}$, with $c$ a temperature-independent constant with the dimension of stress and $\hat{T}=\beta_\alpha T$ the dimensionless temperature) under uniaxial deformation; the volume ratio at fixed pressure is $Q(\hat{T})=\exp(\hat{T}-\hat{T}_0)$ with $\hat{T}_0=0.05$.
Upper panels show the dimensionless force $\hat{f}\equiv fL_0/(2cV_0)$ as a function of the stretch ratio at $\hat{T}=0.05,~0.055,~0.06$, and lower panels show $\hat{f}$ as a function of $\hat{T}$ at $\lambda~(\text{or}~\alpha) = 1.00,~1.05,~1.10$.
(a)~Under $(T,V,L)$ conditions, $\hat{f}$ is proportional to $\hat{T}$ at fixed $\lambda$, confirming purely entropic elasticity.
The inset shows the nonlinearity of $\hat{f}(\lambda)$ over a wider range of $\lambda$.
(b)~Under $(T,P,L)$ conditions, obtained by substituting $Q(\hat{T})$ into Eq.~(\ref{Eq:f_NH}).
Despite the purely entropic elasticity, thermoelastic inversion appears below $\alpha_{\mathrm{inv}}=(1+\hat{T})^{1/3}$ [Eq.~(\ref{Eq:alpha_inv_NH})], and $\hat{f}$ is no longer proportional to $\hat{T}$.
(c)~Under $(T,P,\alpha)$ conditions, corresponding to the correction procedure of Anthony~\textit{et~al.}~\cite{Anthony1942}.
The thermoelastic inversion is eliminated, but $\hat{f}$ grows faster than linearly with $\hat{T}$ at fixed $\alpha$ (inset: wider temperature range), reflecting the residual correction $\Delta_\alpha=-(\beta_\alpha T/3)f$ required to recover the isochoric entropic component.
}\label{Fig:NH}
\end{center}
\end{figure*}

\appendix

\section{Comparison of the volume exponent with dilation data for natural rubber}
\label{App.Z}

Figure~\ref{Fig:zeta} compares the volume exponent given by the total-invariant convention of Sec.~\ref{sec:4A} with values obtained from measurements on natural rubber.
For the natural rubber of Ref.~\cite{Allen1963} at $1.2\lesssim\lambda\lesssim1.7$, the dilation data analyzed by Roe correspond to $\zeta\simeq0.1$--$0.2$, below the neo-Hookean value.
Here, $\zeta$ is one third of the exponent listed in Table~1 of Ref.~\cite{Roe1966}, to leading order in $G/K$.
The stress--stretch curve of the same specimen follows the Mooney--Rivlin form with $r\equiv C_{01}/C_{10}\simeq0.7$~\cite{Roe1966}.
With both terms in the total invariants, this form gives $\zeta\simeq0.5$--$0.6$, whereas the same curve represented by a function $W(T,I_1)$ of the first invariant alone gives $\zeta\simeq0.06$ and $0.16$ at $\lambda=1.44$ and $1.69$, close to these values.
At smaller stretches, this representation becomes singular as $\lambda\to1$ and is not meaningful.

The pressure coefficients of the force measured by Allen \textit{et~al.}~\cite{Allen1971} for four natural rubber vulcanizates at $1.2\lesssim\lambda\lesssim2.1$ provide a more direct determination, since they give $\Delta_L$ itself [Eq.~(\ref{Eq:Shen})]: with the reported stress--stretch relations and thermal expansion coefficient, Eq.~(\ref{Eq:Delta_gamma}) gives $\zeta$ between $-0.2$ and $0.1$.
The available data thus place $\zeta$ of natural rubber at moderate extensions well below the value given by the $I_2$ term in the total invariants, and at or somewhat below that given by the same stress--stretch curve represented by $W(T,I_1)$.

The discrepancy for the $I_2$ term concerns both its coefficient and its volume dependence.
The ratio $r$ depends on how it is determined.
Mooney plots of simple-extension data for unswollen rubbers give $r\simeq0.3$--$1.0$~\cite{Treloar1975}, whereas biaxial experiments give $(\partial W/\partial I_2)/(\partial W/\partial I_1)$ between about $1/8$ and $1/30$, decreasing with increasing $I_2$~\cite{Rivlin1951,Treloar1975}.
The Mooney coefficients obtained from simple extension thus overstate the dependence on $I_2$.
Roe~\cite{Roe1966} gave the corrections for the Mooney--Rivlin form with the volume dependence of the second coefficient left as a parameter, denoted $\mu_2$ in his paper.
In the incompressible limit, Eqs.~(\ref{Eq:DeltaL_MR}) and (\ref{Eq:Deltaalpha_MR}), divided by $Tf$, reduce to his Eqs.~(4.17) and (4.18) with $\mu_2=3$, whereas his analysis of the dilation data gave $\mu_2\approx-1$, for which $\Delta_L$ does not change sign.
Correspondingly, with $\mu_2=3$ the dilation of this specimen would reverse at $\lambda_c=1.63$ (Sec.~\ref{sec:4C}), whereas the measured dilation coefficient is still positive at $\lambda=1.69$~\cite{Roe1966}, a further indication that the total-invariant convention does not apply to the $I_2$ term.
The reanalysis of Sec.~\ref{Sect.6} uses a function of $I_1$ alone and does not involve this term.

\section{Thermoelastic inversion for a purely entropic neo-Hookean solid}
\label{App.E}

To illustrate the distinction between apparent and intrinsic entropic elasticities, we consider a neo-Hookean solid [Eq.~(\ref{Eq:NH})] whose coefficient is proportional to temperature, $C_{10}=c\hat{T}$, where $c$ is a constant with the dimension of stress and $\hat{T}\equiv\beta_\alpha T$ is the dimensionless temperature.
The elasticity of this model is purely entropic: $f_S=f$ and $f_E=0$.
We take $\beta_\alpha$ constant and adopt the incompressible limit of Sec.~\ref{Sect.3}, so that the volume ratio at fixed pressure is $Q(\hat{T})=\exp(\hat{T}-\hat{T}_0)$, where $\hat{T}_0\equiv\beta_\alpha T_0$ is the dimensionless reference temperature.

Figure~\ref{Fig:NH}(a) shows the dimensionless force $\hat{f}\equiv fL_0/(2cV_0)=\hat{T}(\lambda-Q/\lambda^{2})$ under $(T,V,L)$ conditions.
Since $Q$ and $\lambda$ are then fixed, $\hat{f}$ is proportional to $\hat{T}$.
Figure~\ref{Fig:NH}(b) shows the same model under $(T,P,L)$ conditions, obtained by substituting the equilibrium volume $Q(\hat{T})$ into the equation of state [Eq.~(\ref{Eq:f_NH})].
Although the elasticity is purely entropic, the isobaric temperature coefficient at fixed $\lambda$ changes sign at
$\alpha_{\mathrm{inv}}=(1+\hat{T})^{1/3}$, the special case $C_{10}\propto T$ of Eq.~(\ref{Eq:alpha_inv_NH}), obtained from $(\partial\hat{f}/\partial\hat{T})_{P,\lambda}=0$ with $\lambda^{3}=Q\alpha^{3}$: the inversion appears below $\alpha_{\mathrm{inv}}$, and the apparent energetic contribution $f-T(\partial f/\partial T)_{P,L}=\Delta_L>0$ is positive at all strains although $f_E=0$.

Figure~\ref{Fig:NH}(c) shows the model under $(T,P,\alpha)$ conditions, where $\hat{f}=\hat{T}\,Q^{1/3}(\alpha-\alpha^{-2})$ is the same dimensionless force expressed in $\alpha$.
This corresponds to the correction procedure of Anthony \textit{et~al.}~\cite{Anthony1942} for the thermal-expansion-induced change in the natural length.
The inversion is eliminated.
However, $T(\partial f/\partial T)_{P,\alpha}=f_S-\Delta_\alpha=f(1+\hat{T}/3)$ still differs from $f_S=f$, leaving a spurious negative apparent energetic contribution $f-T(\partial f/\partial T)_{P,\alpha}=\Delta_\alpha=-(\beta_\alpha T/3)f$ [Eq.~(\ref{Eq:Deltaalpha_NH})], visible as the faster-than-linear growth of $\hat{f}$ with $\hat{T}$ at fixed $\alpha$ in Fig.~\ref{Fig:NH}(c).
The fixed-$\alpha$ data are thus a genuine isobaric response, but not the isochoric entropic component.
Recovering $f_S$ requires the further correction $\Delta_\alpha$ to isochoric conditions.
Indeed, with $\zeta=1/3$, Eq.~(\ref{Eq:working_alpha}) gives $f_E/f=1-(1+\hat{T}/3)+\hat{T}/3=0$.

\begin{table}[t!]
    \caption{
        Root-mean-square error (in MPa) of the neo-Hookean [Eq.~(\ref{Eq:NH})], Gent [Eq.~(\ref{Eq:WG})], and Yeoh [Eq.~(\ref{Eq:WY}) with $N=3$] models fitted to the reconstructed stress--stretch data at each temperature.
    }
    \label{table:model_comparison}
    \begin{ruledtabular}
        \begin{tabular}{lccccccc}
            & \multicolumn{7}{c}{Temperature (K)} \\
            Model & 283 & 293 & 303 & 313 & 323 & 333 & 343 \\
            \hline
            Neo-Hookean & 0.078 & 0.080 & 0.082 & 0.084 & 0.086 & 0.088 & 0.089 \\
            Gent        & 0.036 & 0.037 & 0.038 & 0.038 & 0.039 & 0.040 & 0.041 \\
            Yeoh        & 0.014 & 0.014 & 0.013 & 0.013 & 0.013 & 0.013 & 0.013
        \end{tabular}
    \end{ruledtabular}
\end{table}

\section{Fitting of the stress--stretch data with hyperelastic models}
\label{App.C}

To select the strain energy density function, the reconstructed stress--stretch data at each temperature ($T=283,293,\ldots,343~\mathrm{K}$; Sec.~\ref{Sect.6}) were fitted with the neo-Hookean [Eq.~(\ref{Eq:NH})], Gent [Eq.~(\ref{Eq:WG})], and Yeoh [Eq.~(\ref{Eq:WY}) with $N=3$] models, which have one, two, and three adjustable parameters, respectively.
As in Sec.~\ref{Sect.6}, the invariant is $I_1=\lambda^2+2Q/\lambda$ and the volume ratio is $Q(T)=\exp\left[\beta_\alpha(T-T_{\mathrm{ref}})\right]$, where $T_{\mathrm{ref}}=293~\mathrm{K}$ and $\beta_\alpha=6.6\times10^{-4}~\mathrm{K^{-1}}$~\cite{Scott1935}.
The engineering stress of each model, $\sigma=(\partial W/\partial\lambda)_{T,Q}$, was fitted to the eleven data points at each temperature by unweighted least squares, so that the fits are dominated by the data at large stretch ratios.
The root-mean-square error is $0.078$--$0.089~\mathrm{MPa}$ for the neo-Hookean model, $0.036$--$0.041~\mathrm{MPa}$ for the Gent model, and $0.013$--$0.014~\mathrm{MPa}$ for the Yeoh model over the seven temperatures (Table~\ref{table:model_comparison}).
The Yeoh model was therefore adopted for the thermoelastic analysis.
Its coefficients are listed in Table~\ref{table:Yeoh_parameters}.
For the Gent model, the fit at $T_{\mathrm{ref}}$ gives $G=0.289\pm0.010~\mathrm{MPa}$ and $J_m=80\pm11$ (standard errors of the fit), which are used in Fig.~\ref{Fig:SeS}(b) and in the comparison of Sec.~\ref{Sect.6}.

\bibliographystyle{apsrev}

\end{document}